\documentclass[prd,aps,twocolumn,superscriptaddress,nofootinbib,floatfix]{revtex4-2}
\usepackage[T1]{fontenc}
\usepackage{lmodern}
\usepackage{amsmath,amssymb,graphicx,booktabs,xcolor}
\usepackage[colorlinks=true,linkcolor=blue!60!black,citecolor=blue!60!black,urlcolor=blue!60!black]{hyperref}
\graphicspath{{../figs/}}
\newcommand{\fa}{f_a}
\newcommand{\Tst}{T_*}
\newcommand{\thd}{\dot\theta}
\newcommand{\DNeff}{\Delta N_{\rm eff}}
\newcommand{\keV}{~\mathrm{keV}}
\newcommand{\GeV}{~\mathrm{GeV}}
\newcommand{\TeV}{~\mathrm{TeV}}

\begin{document}

\title{Spinning in a Bowl: Decoupling the Axion Rotation from Its Charge}

\author{Fatemeh Elahi}
\email{elahi@kit.edu}
\affiliation{Institute for Theoretical Particle Physics (TTP), Karlsruhe Institute of Technology (KIT), 76128 Karlsruhe, Germany}
\affiliation{Institute for Astroparticle Physics (IAP), Karlsruhe Institute of Technology (KIT), Hermann-von-Helmholtz-Platz 1, 76344 Eggenstein-Leopoldshafen, Germany}
\affiliation{PRISMA$^{++}$ Cluster of Excellence and Mainz Institute for Theoretical Physics, Johannes Gutenberg University, 55099 Mainz, Germany}
\author{Shiva Rostam Zadeh}
\email{sh_rostamzadeh@ipm.ir}
\affiliation{School of Particles and Accelerators, Institute for Research in Fundamental Sciences (IPM),
P.O. Box 19395-5531, Tehran, Iran}

\begin{abstract}
A rotating QCD axion field can generate the baryon asymmetry through axiogenesis and the dark-matter abundance through kinetic misalignment. For an axion decay constant $\fa\sim10^9\GeV$, however, a rotation at the vacuum radius that is fast enough to account for the baryon asymmetry carries too much charge and overproduces dark matter.
We show that this tension can be resolved if a temporary positive curvature of the Peccei--Quinn (PQ) potential, which we call a bowl, keeps the field close to the origin until electroweak sphaleron freeze-out. The angular velocity can then be large even at the small charge yield required by the dark matter, without introducing a mechanism to dissipate the rotational energy.
If the bowl is generated by right-handed neutrinos, their own zero-temperature loop corrections bound the saxion mass from above, and stellar cooling then excludes bowls made by only one or two of them. A few right-handed neutrinos of electroweak-scale mass are viable around $\fa\simeq10^9\GeV$, with signatures in dark radiation, axion searches and pion decays.
\end{abstract}

\maketitle

\section{Introduction}\label{sec:intro}
The QCD axion~\cite{Peccei:1977hh,Weinberg:1977ma,Wilczek:1977pj} solves the strong CP problem and is a dark-matter candidate~\cite{Preskill:1982cy,Abbott:1982af,Dine:1982ah}.
The axion is the phase of a complex Peccei--Quinn (PQ) field $P$. If this field rotates in the early Universe, the associated PQ charge can delay the onset of axion oscillations and determine the dark-matter abundance through kinetic misalignment~\cite{Co:2019jts}. The phase velocity can also bias electroweak and strong sphalerons and generate a baryon asymmetry, a mechanism known as axiogenesis~\cite{Co:2019wyp}.

In minimal axiogenesis, the requirements for baryogenesis and dark matter generation are difficult to satisfy simultaneously. The baryon asymmetry depends on the angular velocity $\thd$ at electroweak sphaleron freeze-out, at temperature $\Tst$, whereas the dark-matter abundance from kinetic misalignment depends on the PQ charge yield, $Y_\theta$. We write $P=r\,e^{i\theta}/\sqrt2$, where the phase $\theta$ is the axion and the radial mode $r$ is the saxion, and denote the entropy density at temperature $T$ by $s(T)$. Then,
\begin{equation}
Y_B\simeq c_B\,\frac{\Tst^2\,\thd(\Tst)}{s(\Tst)},\qquad Y_\theta=\frac{r^2\thd}{s},
\label{eq:YB}
\end{equation}
where $Y_B$ is the baryon number yield and $c_B$ is an efficiency of order $0.1$. All quantities in $Y_B$ are evaluated at $\Tst$. The yield $Y_\theta$ is conserved once the rotation has been set up, and can be evaluated at any later time.
If the PQ field has already reached its vacuum radius $r=\fa$ at freeze-out, a given angular velocity fixes both quantities. For an axion decay constant $\fa\sim10^9\GeV$, the angular velocity required to reproduce the observed baryon asymmetry then overproduces dark matter by a factor of about 70~\cite{Co:2025lcs,Co:2022kul}.
Several extensions have been proposed to reconcile the two abundances, either by changing the efficiency or temperature of baryon production, or by reducing the energy or charge in the axion rotation:
lepto-axiogenesis~\cite{Co:2020jtv,Kawamura:2021xpu,Barnes:2022ren}, an $SU(2)_R$ transition~\cite{Harigaya:2021txz}, composite neutrinos~\cite{Chakraborty:2021fkp}, $R$-parity violation~\cite{Co:2021qgl}, helical magnetic fields~\cite{Co:2022kul}, light right-handed neutrinos~\cite{Barnes:2024jap}, dark monopoles~\cite{Co:2025lcs}, axiverse friction~\cite{Asadi:2025cvm,Asadi:2026zbc}, and electroweak symmetry non-restoration~\cite{Badziak:2025fdp}.

Here we explore a different possibility suggested by Eq.~\eqref{eq:YB}. At fixed charge, the angular velocity increases as the orbit radius decreases. A large angular velocity during sphaleron freeze-out therefore need not imply a large axion abundance, provided that $r\ll\fa$ at that time. Suppose that a temporary positive contribution to the curvature of the PQ potential, which we call a \emph{bowl}, keeps the field near the origin until a temperature $T_c<\Tst$. The field rotates rapidly on a small orbit during freeze-out. As the bowl disappears, the orbit moves towards the vacuum radius and the angular velocity decreases at fixed PQ charge. In this way, the observed baryon and dark-matter abundances can be accommodated without a separate mechanism to dissipate the rotational energy.

It may seem difficult for a thermal effect to keep a field with $\fa\sim10^9\GeV$ near the origin until the electroweak epoch. However, the thermal mass only needs to overcome the negative curvature of the zero-temperature potential at the origin. For a quartic potential with its minimum at $\fa$ this is $-m_s^2/2$, where $m_s$ is the saxion mass in the vacuum. For a light saxion, the curvature at the origin is set by $m_s$ rather than $\fa$, and is therefore small even when $\fa$ is large: for $m_s \sim \mathrm{keV}$, a keV-scale thermal mass already suffices to stabilise the origin.

For instance, $N$ Weyl fermions with masses $y|P|$ generate a thermal mass $m_0^2=Ny^2T^2/24$. Increasing their Yukawa coupling strengthens the thermal contribution, but it also increases the negative zero-temperature curvature through the same particles' Coleman--Weinberg correction. The latter grows faster with $y$ than the former, so there is an upper bound on the saxion mass compatible with a bowl that persists through sphaleron freeze-out (Sec.~\ref{sec:cap}).

For $\fa\sim10^9\GeV$ and a small number of species, $N$, this bound lies in the keV range. A saxion of this mass is subject to stellar-cooling constraints: the coloured fermions that realise the QCD anomaly in our setup have PQ-dependent masses, leading to a coupling of the saxion to nucleons. Even the weakest such coupling excludes bowls sourced by one or two species (Sec.~\ref{sec:stars}). Increasing the number of species raises the upper bound on the saxion mass, which can help the saxion evade the stellar-cooling constraints. We find that a few right-handed neutrinos with electroweak-scale vacuum masses can open a viable region near $\fa\simeq10^9\GeV$ (Secs.~\ref{sec:rhn} and~\ref{sec:pheno}).

The rotation dynamics and the efficiency of baryogenesis (Secs.~\ref{sec:bowl} and~\ref{sec:cB}) are independent of what generates the bowl, whereas the cap on the saxion mass, and hence the conflict with stellar cooling, relies on thermal particles in the plasma. The right-handed neutrinos, together with a heavy second Higgs doublet that supplies the QCD anomaly and the coupling to leptons, provide a concrete realisation. There the neutrinos have to be produced through their Yukawa couplings to the lepton doublets before the sphalerons freeze out. Without any cancellations in the seesaw, couplings of the required size also give light-neutrino masses near the observed scale. The resulting dark-radiation, axion and pion-decay signals are discussed in Sec.~\ref{sec:pheno}.

\section{The bowl mechanism}\label{sec:bowl}
\subsection{Potential and orbit}
In $P=r\,e^{i\theta}/\sqrt2$ the phase $\theta$ is the axion and the radius $r$ the saxion.
At zero temperature the potential has its minimum at $r=\fa$, where its curvature is $m_s^2$, with $m_s$ the saxion mass.
The bowl adds a temperature-dependent term $V_{\rm bowl}(r,T)$, whose curvature near the origin is the square of the thermal mass $m_0(T)$, so that $V_{\rm bowl}\simeq\frac12m_0^2(T)r^2$ there. The potential is the sum of the two terms,
\begin{equation}
V(r,T)=\frac{\lambda}{4}\big(r^2-\fa^2\big)^2+V_{\rm bowl}(r,T),\qquad \lambda=\frac{m_s^2}{2\fa^2}.
\label{eq:V}
\end{equation}
We take a domain-wall number of one, so that the vacuum radius equals the axion decay constant.

\begin{figure*}[t]
\centering
\includegraphics[width=\textwidth]{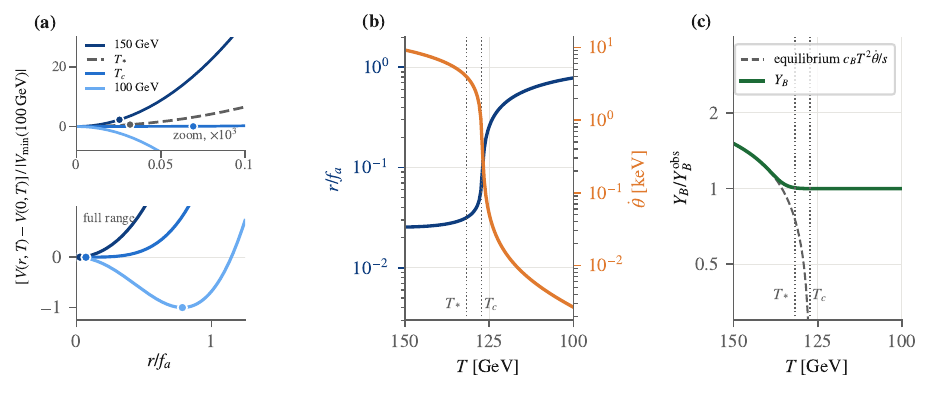}
\caption{The bowl mechanism for the benchmark B2 ($\fa=1.08\times10^9\GeV$, $N=4$ right-handed neutrinos, $m_s=15.6\keV$, $T_c=127.3\GeV$, $c_B=0.105$ with $y_\nu$ mainly into $e$), computed with the one-loop potential (tree level, Coleman--Weinberg and thermal $N$ loops).
\textbf{(a)} Radial potential $V(r,T)-V(0,T)$ at $T=150$~GeV, at $T_*$, at $T_c$ and at $100$~GeV, normalised to the depth of the $T=100$~GeV minimum. Top: zoom on $r<0.1f_a$ (scaled by $10^3$), showing the bowl that holds the orbit near the origin through $T_*$; bottom: full range. Dots mark the radius of the circular orbit that carries the conserved charge $Y_\theta=42$.
Above $T_c$ the thermal mass of the $N$'s makes the origin a minimum (the bowl), and the charge orbits at $r\ll\fa$. At $T_c$ the curvature at the origin vanishes and the orbit moves out smoothly.
\textbf{(b)} Orbit radius and angular velocity. During freeze-out ($\Tst=131.7\GeV$) the field sits at $r\simeq0.03\,\fa$ with $\thd\simeq3.9\keV$. After $T_c$ it moves out towards $\fa$, and $\thd=n_\theta/r^2$ drops by three orders of magnitude, as charge conservation requires.
\textbf{(c)} The baryon asymmetry tracks its equilibrium value $c_B T^2\thd/s$ until the sphalerons decouple near $\Tst$, and freezes at the observed value.}
\label{fig:bowl}
\end{figure*}

A homogeneous rotation carries the charge density $r^2\thd$.
Once the kick that starts the rotation is over (Sec.~\ref{sec:dyn}), we neglect further PQ-charge violation and assume adiabatic expansion. The charge density and entropy density then both fall as $a^{-3}$, with $a$ the scale factor, and the yield $Y_\theta$ stays constant.
The orbit easily keeps up with this slow expansion. Besides the angular velocity $\thd$ there is a second frequency, $\omega_r$, at which the radius oscillates around the circular orbit if it is disturbed. In the bowl $\omega_r\simeq2\thd$, and around freeze-out both are about $10^8$ times larger than the Hubble rate (Appendix~\ref{app:dyn}). We assume a nearly circular initial orbit (Sec.~\ref{sec:dyn}), which then follows the instantaneous minimum of the energy at fixed charge. On this orbit the centrifugal force balances the radial slope of the potential, $V'\equiv\partial V/\partial r$:
\begin{equation}
\thd^2=\frac{V'(r)}{r},\qquad r^2\thd=Y_\theta s .
\label{eq:orbit}
\end{equation}
We verify the uniqueness and radial stability of this orbit throughout the evolution for all benchmarks in Table~\ref{tab:bench} (Appendix~\ref{app:dyn}).
As the Universe cools the bowl fades, and the orbit drifts outwards and the rotation slows down while the PQ charge stays fixed (Fig.~\ref{fig:bowl}).

\subsection{What the observed abundances fix}
In minimal axiogenesis the dark matter and the baryons constrain the same quantity. Here, they constrain two different ones.
The dark matter fixes the charge: $\Omega_ah^2=0.12$ requires $Y_\theta\simeq38\,(\fa/10^9\GeV)$.
This follows from kinetic misalignment. Long after the bowl has ended, the field rotates at $r=\fa$ with $\thd=Y_\theta s/\fa^2$. Around the QCD transition the axion potential grows until the axion can no longer cross the potential barrier and starts to oscillate. The ratio of its energy density to the entropy density is then $\rho_a/s\simeq2\,m_aY_\theta$, roughly two axions per unit of charge, and since $m_a\propto1/\fa$ the required charge grows as $\fa$. We obtain the coefficient by solving the axion equation of motion through the transition with a temperature-dependent axion mass~\cite{Borsanyi:2016ksw}.
The baryon asymmetry fixes the angular velocity at $\Tst=131.7\GeV$, the temperature at which the electroweak sphalerons freeze out~\cite{DOnofrio:2014rug}.
The rotation acts on the plasma as a chemical potential for baryon number, and Eq.~\eqref{eq:YB} relates the two, with an efficiency $c_B$ that depends on which Yukawa couplings carry the PQ phase (Sec.~\ref{sec:cB}).
For the efficiencies we find, the observed $Y_B$ needs $\thd(\Tst)$ of a few keV.
With the charge fixed by the dark matter, Eq.~\eqref{eq:orbit} then puts the field at a few per cent of $\fa$ during freeze-out, deep in the bowl.

\subsection{The end of the bowl and the saxion mass}
The bowl must end after freeze-out, so that the field can reach its vacuum.
Whether it is still present depends on the curvature of the potential near the origin,
\begin{equation*}
V''(0,T)=m_0^2(T)-\mu_0^2 .
\end{equation*}
The first term is the thermal mass, which holds the field at the origin and falls as the Universe cools. The second is the size of the negative zero-temperature curvature, which pulls the field outwards and does not change with temperature. For the tree-level potential in Eq.~\eqref{eq:V}, $\mu_0^2=m_s^2/2$. Loops of the particles that make the bowl add to this pull. For the fermions of Sec.~\ref{sec:cap}, in the range of couplings we use, they at most double it, so $m_s^2/2\le\mu_0^2\le m_s^2$.

We define $T_c$ as the temperature at which the two terms cancel, $m_0^2(T_c)=\mu_0^2$; for fermions this condition is Eq.~\eqref{eq:capcond} below. Above $T_c$ the origin is a minimum. Below $T_c$ it is a maximum, and a field at rest there would roll away. The rotating field is never at the origin, because its charge keeps it on an orbit of finite radius. Its orbit therefore does not jump at $T_c$ but grows continuously towards $\fa$, and the rotation slows down as it does so.

The curvature at the origin also sets the angular velocity during freeze-out. At small radius $V'(r)\simeq V''(0,T)\,r$, so the first relation in Eq.~\eqref{eq:orbit} becomes
\begin{equation*}
\thd^2\simeq m_0^2(T)-\mu_0^2=m_0^2(T)-m_0^2(T_c).
\end{equation*}
For a thermal mass $m_0\propto T$, this gives at freeze-out
\begin{equation}
\thd(\Tst)\simeq m_0(T_c)\sqrt{\frac{\Tst^2}{T_c^2}-1}.
\label{eq:thdTc}
\end{equation}
The charge $Y_\theta$ does not appear in this result. Near the origin the potential is quadratic, so the field behaves like a harmonic oscillator, whose frequency depends on the curvature of the potential but not on the size of the orbit. The charge determines the size instead: from $r^2\thd=Y_\theta s$, a larger charge gives a wider orbit with the same angular velocity. This is how the bowl separates the baryon asymmetry, which depends on $\thd$, from the dark matter, which depends on $Y_\theta$. The separation is exact only for a quadratic potential, but at the benchmark B2 the higher-order terms change $\thd(\Tst)$ by less than 1\%.

Three requirements restrict $T_c$ and $m_s$. First, baryogenesis needs $\thd(\Tst)$ of a few keV. Since $m_0(T_c)=\mu_0$ is between $m_s/\sqrt2$ and $m_s$, Eq.~\eqref{eq:thdTc} then points to a saxion mass of a similar order. Lowering $T_c$ speeds up the rotation, even though $m_0(T_c)\propto T_c$: Eq.~\eqref{eq:thdTc} can be written as $m_0(\Tst)\sqrt{1-T_c^2/\Tst^2}$, which grows as $T_c$ falls at fixed coupling. The increase is stronger still at fixed $m_s$, where $m_0(T_c)\ge m_s/\sqrt2$. Second, for a thermal particle source $m_s$ has an upper bound proportional to $T_c^2$ (Sec.~\ref{sec:cap}), which limits how far $T_c$ can be lowered. Third, stellar cooling requires $m_s\gtrsim15\keV$ in the region of interest (Sec.~\ref{sec:stars}). If $T_c$ is too close to $\Tst$ the rotation is too slow, and if it is too low the upper bound on $m_s$ falls below the stellar one. The viable models lie in between, at $T_c\approx0.85$--$0.97\,\Tst$.

\subsection{Stability of the orbit and initial conditions}\label{sec:dyn}
In our calculations, the field already rotates coherently on a nearly circular orbit before freeze-out. We take this as a starting point and do not specify how the rotation began. A complete model would have to explain its origin, subject to a few conditions. The orbit should be close to circular, since radial oscillations that are not damped later end up as dark radiation. The rotation should also avoid breaking up into clumps, or the radial motion this leaves behind must be damped. The right-handed neutrinos that maintain the bowl must be present in the plasma from the start of the rotation. Finally, the PQ-breaking operator that sets the field rotating must be weak enough today to preserve the axion solution to the strong CP problem. The simplest realisation, a kick from a single higher-dimensional operator, does not meet all of these conditions by itself. Appendix~\ref{app:init} discusses them in detail, together with the most promising ways to satisfy them.

On a nearly circular orbit, the centrifugal barrier keeps the field away from the origin. As the curvature changes sign at $T_c$, the orbit moves outwards adiabatically and the induced radial oscillation is negligible for the benchmarks considered here.
A potential flatter than quadratic can lead to fragmentation of a rotating condensate into Q-balls, because spatial clumping may then lower the energy at fixed charge. Around freeze-out the potential in the bowl has a positive quartic term, and this instability is absent (Appendix~\ref{app:dyn}).
For an initially coherent condensate, thermal fluctuations during freeze-out are too small compared to the orbit radius (at most about $40\GeV$, against $r\simeq3\times10^7\GeV$ at B2) to drive the field through the origin and form strings at $T_c$. With a domain-wall number of one, no stable domain walls are expected.

During sphaleron freeze-out the orbit satisfies $M_N\ll T$ (for B2, $M_N\simeq6.9\GeV$ at $\Tst$), so the right-handed neutrinos of Sec.~\ref{sec:rhn} remain relativistic while the bowl is required.

\section{The baryon-asymmetry efficiency $c_B$}\label{sec:cB}
\subsection{From rotation to baryon number}
The efficiency $c_B$ in Eq.~\eqref{eq:YB} measures how much of the bias set up by the rotation reaches baryon number.
A rotating phase on a Yukawa coupling acts as a chemical potential for that interaction, pushing charge from the right-handed fermion into the left-handed doublet, or back.
The electroweak sphalerons see only the doublets, so a chiral shift in a lepton flavour becomes a lepton number, which they convert into baryons.
For quarks the same shift is undone by the strong sphalerons, which relax quark chirality much faster than the electroweak sphalerons act.
When all relevant reactions are in equilibrium, $c_B$ is determined by the susceptibilities. Reactions that compete with the Hubble expansion, such as those involving right-handed neutrinos in our model, require a rate-dependent treatment.

We compute $c_B$ from the network of chemical potentials in the broken electroweak phase at $\Tst$, with gauge interactions, CKM mixing, Yukawa and strong-sphaleron rates and the electroweak sphaleron (Appendix~\ref{app:cB}).
As a check, in the standard limits it gives back the familiar ratios $B/(B-L)=28/79$ and $12/37$ in the symmetric and broken phases, respectively.
Table~\ref{tab:cB} collects the results.
If the PQ phase sits only on quarks, or only on the colour anomaly, the strong sphalerons wash it out and $c_B\approx0$.
Each lepton that carries the phase adds $c_B\simeq0.05$, so in our DFSZ-type~\cite{Dine:1981rt,Zhitnitsky:1980tq} axiogenesis the asymmetry is carried by the lepton Yukawa couplings; with $\mu$ and $\tau$, $c_B\simeq0.1$. Since these couplings are proportional to $r$, the $\mu$ and $\tau$ Yukawa rates are smaller in the bowl than at $r=\fa$, by $(r/\fa)^2\sim10^{-3}$. They are still much faster than the Hubble expansion, so $c_B$ changes by at most 3\% (Appendix~\ref{app:cB}).

\subsection{Right-handed neutrinos in the network}
The bowl of Sec.~\ref{sec:rhn} adds $N$ right-handed neutrinos whose Yukawa couplings to the lepton doublets are close to equilibrium at $\Tst$.
The neutrinos can store lepton number, and this shifts $c_B$ in a direction that depends on the flavour they couple to (Table~\ref{tab:cB}). The rotation acts on $\mu$ and $\tau$, whose masses carry the PQ phase. If $y_\nu$ is democratic or points to $\mu$, the right-handed neutrinos absorb part of the resulting lepton asymmetry, and $c_B$ falls by 15--35\%.
If $y_\nu$ points mainly to the electron, they leave $\mu$ and $\tau$ alone. The rotation does not act on the electron flavour, but the sphalerons produce an electron-flavour asymmetry together with the baryons, and this works against further baryon production. The right-handed neutrinos take up part of it, the opposing effect becomes weaker, and $c_B$ rises by about 10\%.
Their PQ-charged helicity flip is slow and changes $c_B$ by at most 3\%.
For the flavour assignments and slow Majorana flip considered here, partial equilibration interpolates between the results without and with the right-handed-neutrino reservoir.

The same neutrinos would do little for normal axiogenesis, where the field already sits at $r=\fa$ during freeze-out. There they change $c_B$ by tens of per cent, and by at most a factor of about three if their Majorana helicity flip is fast and its PQ charge has the favourable sign. Right-handed neutrinos help much more at high temperature, as in lepto-axiogenesis~\cite{Co:2020jtv}.

\begin{table}[t]
\caption{Baryon-asymmetry efficiency $c_B$, defined by $Y_B=c_B\Tst^2\thd/s$, in the broken phase at $\Tst$. ``PQ phase on'' lists the fermions whose masses carry the phase; $u$ carries the colour anomaly in every row. The right columns include $N$ right-handed neutrinos with $y_\nu$ at the equilibration threshold, for the indicated flavour structure of $y_\nu$.}
\label{tab:cB}
\begin{ruledtabular}
\begin{tabular}{lccccc}
PQ phase on & no $N_k$ & $N$ & democratic & $e$ only & $\mu$ only \\
\hline
quarks only & $\approx0$ & -- & -- & -- & -- \\
$\mu$ & 0.0488 & 8 & 0.0338 & 0.0546 & 0.0144 \\
 & & 10 & 0.0319 & 0.0550 & 0.0123 \\
$\mu,\tau$ & 0.0975 & 3 & 0.0820 & 0.1055 & 0.0781 \\
 & & 4 & 0.0783 & 0.1067 & 0.0752 \\
 & & 5 & 0.0751 & 0.1076 & 0.0731 \\
 & & 8 & 0.0676 & 0.1093 & 0.0690 \\
 & & 10 & 0.0639 & 0.1100 & 0.0673 \\
\end{tabular}
\end{ruledtabular}
\end{table}

\section{A cap on the saxion mass}\label{sec:cap}
\subsection{Fermion sources}
Let the bowl come from $N$ Weyl fermions with masses $M=y\,r/\sqrt2$ set by a Yukawa coupling $y$ to $P$.
Their one-loop contribution to the potential has a thermal part and a vacuum part. The thermal part is the free energy of the fermion gas, which depends on $r$ through $M$. For $M\ll T$ it is
\begin{equation*}
V_T\simeq{\rm const}+\frac{N}{24}M^2T^2={\rm const}+\frac12\,\frac{Ny^2T^2}{24}\,r^2,
\end{equation*}
so the thermal mass is $m_0^2=Ny^2T^2/24$. This is the curvature at the origin, which is what we need: its sign decides whether the bowl is present, and the orbit during freeze-out lies where $M\ll T$ (at B2, $M_N/T\simeq0.05$ at $\Tst$). At large radius, where $M\gtrsim T$, the fermions become rare and the thermal term fades; our numerical results use the full thermal function.

The vacuum part is the Coleman--Weinberg potential,
\begin{equation*}
V_{\rm CW}=-\frac{2N}{64\pi^2}M^4\Big(\ln\frac{M^2}{\mu^2}-\frac32\Big),
\end{equation*}
with $\mu$ the renormalisation scale. It comes from the vacuum fluctuations of the same $N$ species. It depends on their number and mass, but not on how many of these particles are present in the plasma, and therefore does not fade as the Universe cools. Being of order $r^4\ln r$, it has no curvature at the origin, but it lowers the potential at large $r$ and so shifts the position of the minimum and the saxion mass. We hold these at $\fa$ and $m_s$, which requires a larger quadratic term,
\begin{equation*}
\mu_0^2=\frac{m_s^2}{2}+\frac{Ny^4\fa^2}{32\pi^2}
\end{equation*}
(Appendix~\ref{app:cap}). The first term is already present at tree level; the second is new. In this way the fermions that make the bowl also increase the outward pull. The thermal mass grows as $y^2$, the pull as $y^4$.

The bowl ends when the thermal mass has fallen to the total outward pull $\mu_0^2$,
\begin{equation}
m_0^2(T_c)=\frac{Ny^2T_c^2}{24}=\frac{m_s^2}{2}+\frac{Ny^4\fa^2}{32\pi^2}.
\label{eq:capcond}
\end{equation}
The right-hand side is fixed, so for given $\fa$, $m_s$ and $N$ the coupling $y$ sets $T_c$. We choose it so that $T_c$ gives the observed $Y_B$ through Eq.~\eqref{eq:thdTc}.

Solved for the saxion mass, Eq.~\eqref{eq:capcond} reads
\begin{equation*}
m_s^2=\frac{NT_c^2}{12}\,y^2-\frac{N\fa^2}{16\pi^2}\,y^4 .
\end{equation*}
As $y$ increases at fixed $T_c$, $\fa$ and $N$, the right-hand side first rises, then falls. Its maximum is at $y^2=y_{\rm opt}^2\equiv2\pi^2T_c^2/(3\fa^2)$, where the second term is half the first, and gives
\begin{equation}
m_s\le\frac{\pi}{6}\sqrt N\,\frac{T_c^2}{\fa}\approx8.8\keV\,\sqrt N\,\Big(\frac{T_c}{130\GeV}\Big)^2\Big(\frac{10^9\GeV}{\fa}\Big).
\label{eq:cap}
\end{equation}
At larger $m_s$ no Yukawa coupling can satisfy both the thermal and vacuum constraints in Eq.~\eqref{eq:capcond}.
Below the cap there are two solutions for $y^2$. Both give a working bowl. For the same $m_s$ and angular velocity, the larger coupling only means heavier fermions, for example $M(\fa)=259\GeV$ instead of $217\GeV$ at B2, and we have checked that the orbit remains unique at our benchmarks. Since the rotation is fastest close to the point where the two solutions merge, including the larger coupling would extend the allowed region by only about $3\%$ in $\fa$. We therefore use the smaller coupling unless stated otherwise; the negative zero-temperature curvature $\mu_0^2$ then does not exceed $m_s^2$. At the cap the two solutions merge, $\mu_0^2=m_s^2$ and $M(\fa)\approx1.8\,T_c$.

\subsection{Bosonic and Higgs-portal bowls}
The vacuum potential is a sum of zero-point energies, which are positive for bosons and negative for fermions. Bosons whose masses come from $P$ therefore have a Coleman--Weinberg term of the opposite sign, which raises the potential at large $r$. At fixed $\fa$ and $m_s$ this reduces $\mu_0^2$ instead of increasing it, so there is no cap of the form of Eq.~\eqref{eq:cap}.
If the bosons are too heavy in the vacuum, however, the transition becomes first order and leaves a saxion oscillation that overcloses the Universe; avoiding this gives a bound about two times stronger than Eq.~\eqref{eq:cap}.
In a Higgs-portal bowl, $P$ has a positive mass term of its own and a coupling $-\lambda_{HP}|P|^2|H|^2$. The origin is stable while the electroweak symmetry is restored, and the Higgs condensate, of size $v$, then makes the curvature negative. The saxion mass comes from this term, so $m_s^2\lesssim\lambda_{HP}v^2$ up to a factor of order one. The same coupling shifts the Higgs mass parameter by about $\lambda_{HP}\fa^2$ in the vacuum. Without a cancellation this shift cannot exceed $v^2$, hence $\lambda_{HP}\lesssim v^2/\fa^2$ and $m_s\lesssim v^2/\fa$.
These bounds assume weakly coupled particles that get their mass from $P$ and are treated at one loop, and for bosons a transition without a jump. We have scanned up to 100 bosonic species. Under these assumptions, and since $T_c<\Tst$, the sources considered here obey $m_s\lesssim(0.3$--$0.5)\sqrt N\,\Tst^2/\fa$.
The larger coefficient is the $\pi/6$ of Eq.~\eqref{eq:cap}, for fermions, with $T_c$ replaced by its largest possible value $\Tst$. The smaller one is for bosons (Appendix~\ref{app:cap}). Two cases lie outside these assumptions. Supersymmetric cancellations between bosons and fermions restore a nearly quadratic potential, in which the rotation fragments into Q-balls, and strongly coupled sectors are not covered, because for them neither the thermal mass nor the vacuum potential can be computed at one loop.

While Eq.~\eqref{eq:thdTc} holds for any small circular orbit in a bowl with curvature proportional to $T^2$, the mass cap assumes perturbative sources at one loop, and the stellar exclusion below also uses the anomaly-induced saxion coupling.

\section{Stellar cooling and the saxion couplings}\label{sec:stars}
\subsection{Couplings required by the anomaly}
In the anomaly realisations considered here, with a domain-wall number of one, at least one coloured fermion has a mass proportional to $|P|$ and carries the QCD anomaly.
The saxion couples to it with strength $m/\fa$, and through the quark content of the nucleon also to nucleons.
The coupling is weakest when this fermion is the up quark.
With $f_{Tu}$ the fraction of the nucleon mass $m_N$ carried by the up quark, averaged over protons and neutrons as appropriate for helium~\cite{Hoferichter:2015dsa},
\begin{equation}
g_N=f_{Tu}\,\frac{m_N}{\fa},\qquad f_{Tu}\simeq0.0165\pm0.004.
\label{eq:gN}
\end{equation}
A down quark or a heavy KSVZ quark~\cite{Kim:1979if,Shifman:1979if} gives a coupling two to four times larger.
If the saxion mixes with the Higgs (Sec.~\ref{sec:hd}), it also couples to electrons. In bremsstrahlung the emission from the electron and from the nucleus then partly cancels, so the two couplings are constrained in combination (Appendix~\ref{app:stars}).

\subsection{Stellar bounds at keV masses}
At keV masses saxions are produced in the cores of red-giant (RG) and horizontal-branch (HB) stars.
We take RG resonant (plasmon) conversion and HB continuum emission from Ref.~\cite{Hardy:2016kme}. For RG electron--helium bremsstrahlung we compute the emission of a massive scalar over a red-giant core profile and normalise it to the massless estimate of Ref.~\cite{Bottaro:2023gep} (Appendix~\ref{app:stars}).
Resonant conversion needs the saxion to be lighter than the plasma frequency of the RG core, about 15--18~keV, so this bound weakens steeply above $15\keV$.
It sets the floor of the window for $\fa\gtrsim0.85\times10^9\GeV$. Bremsstrahlung takes over just above the floor, and also limits the Higgs mixing of Sec.~\ref{sec:hd}.
SN~1987A bounds on the saxion--nucleon coupling~\cite{Joseph:2026nut} are not limiting here.

\subsection{Exclusion of bowls with one or two species}
\begin{figure*}[t]
\centering
\includegraphics[width=0.95\textwidth]{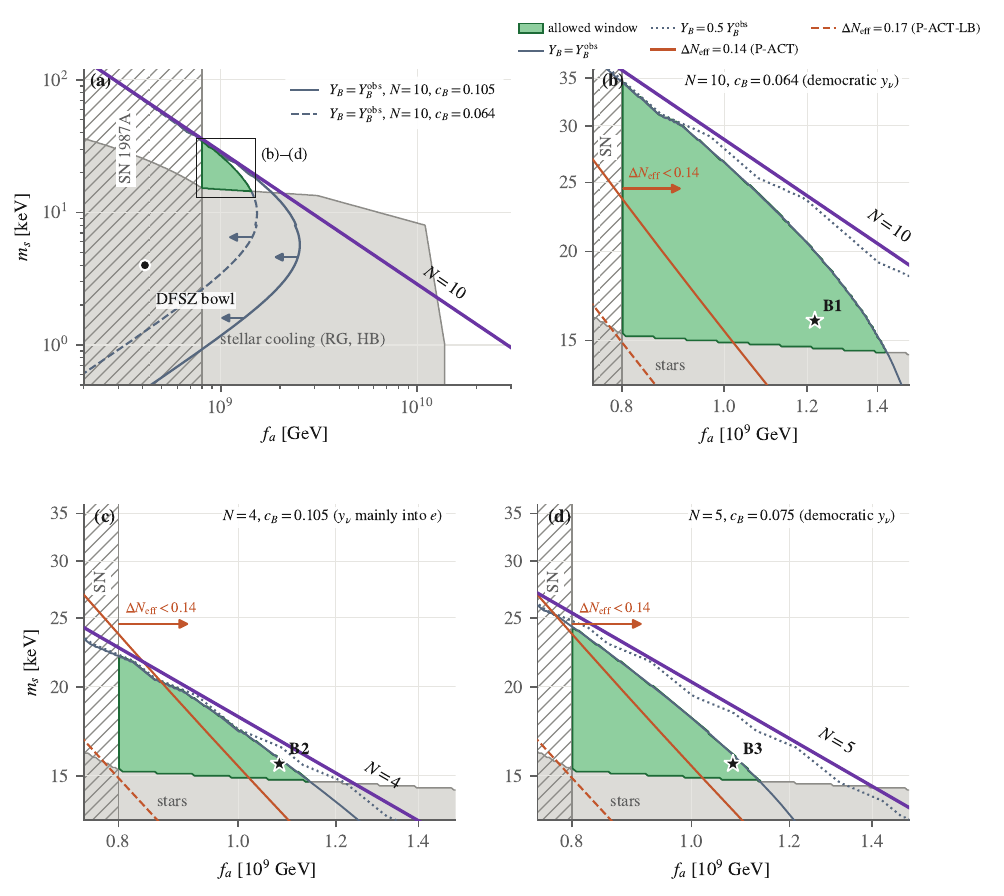}
\caption{Allowed values of the PQ scale $\fa$ and the saxion mass $m_s$.
\textbf{All panels.} Purple line: the upper bound on $m_s$ from the one-loop cap, $m_s\le(\pi/6)\sqrt N\,\Tst^2/\fa$, for a bowl of $N$ species.
Grey: excluded by stellar cooling (Appendix~\ref{app:stars}). Hatched: excluded by SN~1987A (Sec.~\ref{sec:sn}).
Solid and dashed blue-grey lines: the largest baryon asymmetry compatible with the cap equals the observed one, for the stated $c_B$; to their left $Y_B$ is large enough.
Green: the region that satisfies all of these conditions.
\textbf{(a)} Overview for $N=10$.
The two baryon-asymmetry lines are both for $N=10$, with $c_B=0.105$ ($y_\nu$ mainly into $e$, solid) and $c_B=0.064$ (democratic $y_\nu$, dashed); the arrows point to the allowed side. The green region uses $c_B=0.064$.
Above $\fa=2.5\times10^9\GeV$ we use an analytic estimate of $Y_B$ calibrated to the full evolution.
The dot marks a DFSZ-type Higgs-portal bowl, and the box the range of the other panels.
\textbf{(b)--(d)} The window for $N=10$, 4 and 5, with the $c_B$ given in each panel.
On the dotted line the baryon asymmetry is half of the observed one.
Orange: the P-ACT (solid) and P-ACT-LB (dashed) limits on $\DNeff$ for $\Lambda=3\GeV$, which are not imposed on the green region; the arrow points to the side allowed by P-ACT.
Stars: the benchmarks of Sec.~\ref{sec:window}.}
\label{fig:nogo}
\end{figure*}

Figure~\ref{fig:nogo}(a) compares the cap with the stellar exclusion for the coupling of Eq.~\eqref{eq:gN}.
For the thermal particle sources and anomaly couplings studied here, bowls with one or two species are excluded when both abundances are required; three species survive in a small corner (Sec.~\ref{sec:n3}).
A DFSZ-type Higgs-portal bowl lies far inside the exclusion.

Going to larger $\fa$, where $g_N$ is weaker, does not help.
The stars allow the saxion at every mass only for $\fa\gtrsim1.4\times10^{10}\GeV$, where $g_N$ falls below the resonant limit, and there the bowl can no longer make the baryon asymmetry.
For thermal fermion sources the angular velocity of Eq.~\eqref{eq:thdTc} is largest for $T_c=\Tst/\sqrt2$ and the coupling at the cap, $y=y_{\rm opt}$, which gives
\begin{equation}
\thd(\Tst)\le\frac{\pi\sqrt N}{12}\,\frac{\Tst^2}{\fa}\approx4.5\keV\,\sqrt N\,\Big(\frac{10^9\GeV}{\fa}\Big).
\label{eq:thdmax}
\end{equation}
At $\fa=1.4\times10^{10}\GeV$ the required angular velocity then needs hundreds of species, which for right-handed neutrinos would mean $\sum m_\nu\gtrsim1$~eV.
Larger couplings, $y>y_{\rm opt}$, raise this bound by up to $\sqrt2$, provided that the transition remains smooth, which a second minimum in the vacuum could prevent.

\section{A bowl of right-handed neutrinos}\label{sec:rhn}
\subsection{Model}
Since the cap grows as $\sqrt N$, a bowl of several species can reach the saxion masses above about $15\keV$ that the stars allow.
Right-handed neutrinos are obvious candidates: they are gauge singlets, their masses can come from $P$, and their Yukawa couplings to the lepton doublets bring them into the plasma.
We take $N$ Weyl fermions $N_i$ with Yukawa couplings $y_i$ to $P$, and couplings $y_\nu$ to the lepton doublets $L_\alpha$ and the Standard-Model-like Higgs doublet $H_1$,
\begin{equation}
\mathcal L\supset-\frac{y_i}{2}P\,N_iN_i-y_\nu^{\alpha i}\,\bar L_\alpha\tilde H_1N_i+\mathrm{h.c.}
\label{eq:LN}
\end{equation}
The $N_i$ get masses $M_{N_i}=y_ir/\sqrt2$, and the light neutrinos get seesaw masses.
One detail needs care. The $3\times N$ matrix $y_\nu$ has rank at most three, so for equal $y_i$, $N-3$ combinations of the $N_i$ would never be produced.
Percent-level splittings of the $y_i$ avoid this and change the cap by less than $10^{-3}$ (Appendix~\ref{app:charges}).
Below, $y$ and $M_N$ denote the common values.

The model also requires a coloured fermion to realise the QCD anomaly and leptons whose Yukawa interactions communicate the PQ phase to the sphaleron network.
We provide the last two with a PQ symmetry of DFSZ type.
A heavy PQ-charged doublet $H_2$, with mass $m_2$, couples to $P$ through the trilinear term $A\,P\,H_1^\dagger H_2$.
Once $H_2$ is integrated out, the masses of the fermions that couple to it scale with $|P|$.
We define $\Lambda\equiv A\fa/(\sqrt2m_2)$, with $A$ taken real in this convention, and $\tan\beta\equiv v_1/v_2=m_2/\Lambda$, where $v_1$ and $v_2$ are the doublet vacuum expectation values in the heavy-doublet limit, normalised so that $v=\sqrt{v_1^2+v_2^2}=174\GeV$.
We put the up quark, the muon and the tau on $H_2$: the up quark carries the anomaly with the weakest nucleon coupling, and $\mu$ and $\tau$ carry the PQ phase that drives baryogenesis.
All other fermions couple to $H_1$.
The $H_2$ couplings must be flavour-aligned with those of $H_1$, which is radiatively stable (Appendix~\ref{app:charges}), and the induced Higgs portal changes the bowl by at most a few per cent.
With this assignment the colour anomaly coefficient is $\mathcal N=\frac12$ and the electromagnetic one is $\mathcal E=-\frac23$, so their ratio is $\mathcal E/\mathcal N=-4/3$ (Appendix~\ref{app:charges}). The axion has nucleon couplings $C_p=-C_n=0.41$, so its neutron coupling is much larger than in KSVZ models.

The heavy doublet is only one way to supply the anomaly and the PQ-dependent lepton masses, and its flavour structure, collider limits and pion-decay signal follow from this choice, not from the mechanism.
The free parameters are $\fa$, $N$, $m_s$, $m_2$, $\Lambda$ and the placement of fermions on $H_2$; observations fix $Y_\theta$ and $Y_B$, and the latter determines $y$.

\subsection{The window}\label{sec:window}
Figure~\ref{fig:nogo}(b)--(d) shows the allowed region.
It is bounded by stars from below, by the cap from above, by the baryon asymmetry at large $\fa$ and by SN~1987A at small $\fa$.
The SN~1987A edge, $\fa>0.8\times10^9\GeV$, comes from the large neutron coupling of the axion (Sec.~\ref{sec:sn}).
The stellar floor near $m_s\approx15\keV$ is where resonant conversion in the RG core ends. It depends on the core density in the stellar model of Ref.~\cite{Hardy:2016kme}, and we estimate its uncertainty in Appendix~\ref{app:stars}.

The size of the window is set mostly by the number of species.
For $N=10$ with democratic $y_\nu$ it spans $\fa\approx(0.8$--$1.4)\times10^9\GeV$ and $m_s\approx15$--$34\keV$.
With fewer species the cap comes down and the region narrows. With the stellar bounds adopted here (Appendix~\ref{app:stars}) and the tighter P-ACT dark-radiation bound ($\DNeff<0.14$), the smallest viable multiplicity is $N=4$. For $y_\nu$ predominantly coupled to the electron flavour the window is then comfortably open, while for democratic couplings it is only marginally so, and $N=5$ is the first comfortable case. A much narrower region with $N=3$ remains compatible with P-ACT-LB, as discussed in Sec.~\ref{sec:n3}.
It extends to larger $\fa$ for the most favourable flavour structure of $y_\nu$, or if the bowl supplies only part of the baryon asymmetry.
The neutrinos must also be close to equilibrium. We measure this by $K$, the ratio $\Gamma/H$ of their production rate through $y_\nu$ to the Hubble rate, evaluated at $T=130\GeV$. For $K\gg1$ they reach their full equilibrium abundance, and for $K\lesssim1$ there are too few of them to hold the field. The observed $Y_B$ needs $K$ of at least about 2--5, which in a minimal seesaw corresponds to $\sum m_\nu\gtrsim0.02$--$0.09$~eV (Appendix~\ref{app:cap}).
The dark matter fixes $Y_\theta$ at each point. To the extent that the orbit remains deep in the bowl, however, the charge determines the radius rather than the angular velocity (Eq.~\eqref{eq:thdTc}); the leading baryogenesis constraint is therefore independent of $Y_\theta$.

Table~\ref{tab:bench} lists points across the window, each computed with the full evolution of the orbit and of $Y_B$.
We use three benchmarks.
B2 has $N=4$ with $y_\nu$ mainly into $e$ and sits near the stellar floor; it is our main benchmark, and Fig.~\ref{fig:bowl} shows its evolution.
B3, shown in Fig.~\ref{fig:nogo}(d) and described below, has the same $\fa$ and $m_s$, but $N=5$ and democratic $y_\nu$.
B1 has $N=10$ with democratic $y_\nu$.
B2 and B3 are economical realisations: they need only a few right-handed neutrinos and are compatible with all the bounds adopted here. They lie close to the stellar floor, so a dedicated red-giant calculation would test them directly. Larger $N$ opens points further from it.

B1 shows how the constraints relax with more species. It reproduces $Y_B$ with democratic couplings and needs no cancellations in the seesaw. It lies further below the cap, so its right-handed neutrinos do not have to be as close to their full equilibrium abundance (Appendix~\ref{app:cap}). The saxion coupling is smaller relative to the stellar bound, and there is less dark radiation (Table~\ref{tab:bench}). B1 is also not a special point: the window around it is much wider and extends well above the stellar floor (Fig.~\ref{fig:nogo}). We nevertheless use B2 as the main benchmark, because it shows that the mechanism works with only a few species.

B2 and B3 differ in the number of species because they differ in $c_B$. In B2 $y_\nu$ points mainly to the electron. The right-handed neutrinos then raise $c_B$ to $0.105$ (Sec.~\ref{sec:cB}), and four species are enough. In B3 they couple to all flavours, store part of the lepton asymmetry, and lower $c_B$ to $0.075$. The rotation must then be faster, which needs a lower $T_c$ and hence a higher cap: five species.

The electron-dominated flavour structure of B2 needs a comment. In a seesaw without cancellations (real $R$ in Appendix~\ref{app:charges}) and with nearly degenerate $M_N$, the flavour weights $\sum_k|y_\nu^{\alpha k}|^2$ are fixed by oscillation data to be proportional to $\sum_im_i|U_{\alpha i}|^2$. For normal ordering the electron share is then only 6--26\%, and for inverted ordering about one half, so the couplings never point mainly to the electron. B2 therefore requires cancellations in the seesaw, that is, an approximately conserved lepton number, and its $\sum m_\nu$ entry in Table~\ref{tab:bench}, derived for real $R$, does not apply to it. Without cancellations $c_B$ falls to the democratic value, $0.078$, and $Y_B$ at B2 to $0.79\,Y_B^{\rm obs}$, even at the smallest $T_c$ allowed by the cap. One more species is enough to recover it. With $N=4$ and no cancellations a small region survives at lower $\fa$, where $\DNeff$ is close to the P-ACT limit. B3 in Fig.~\ref{fig:nogo}(d), the same $\fa$ and $m_s$ with $N=5$ and democratic $y_\nu$, reproduces $Y_B$ at $T_c=120.3\GeV$, with $\thd(\Tst)=6.6\keV$ and $M_N(\fa)=206\GeV$. The stellar, supernova and dark-radiation constraints on B3 are the same as on B2. They depend on $m_s$ and on the couplings of the saxion and the axion in the vacuum, which are fixed by $\fa$ and the heavy doublet. Most saxions are produced at temperatures around $1\GeV$ and below, long after the bowl has ended and the right-handed neutrinos have decayed.

\begin{table*}[t]
\caption{Benchmark points of the right-handed-neutrino bowl ($c_B=0.064$, except B2 with $c_B=0.105$; $u,\mu,\tau$ on $H_2$; $m_2=0.5\TeV$, $\Lambda=3\GeV$).
$T_c$ is tuned to $Y_B=8.6\times10^{-11}$; the value in brackets is the minimum allowed by the cap.
$g_N/g_\star$ is the ratio of the saxion--nucleon coupling to the strongest stellar bound.
The SN~1987A column gives the axion coupling relative to its limit (Sec.~\ref{sec:sn}).
$\sum m_\nu$ is the minimum for which the partially equilibrated $N$ population still reproduces $Y_B$ (Appendix~\ref{app:cap}).
$\DNeff$ includes $0.03$ from thermal axions and uses the exponential decay law (Appendix~\ref{app:relic}).
The benchmark B2 is in bold; B1 is the point at $\fa=1.22\times10^9\GeV$.}
\label{tab:bench}
\scriptsize\setlength{\tabcolsep}{3pt}
\begin{ruledtabular}
\begin{tabular}{cccccccccccc}
$\fa$ [GeV] & $N$ & $m_s$ [keV] & $T_c$ [GeV] & $M_N(\fa)$ [GeV] & $\thd(\Tst)$ [keV] & $g_N/g_\star$ & SN & $\sum m_\nu$ [eV] & $Y_s$ & $\tau_s$ [s] & $\DNeff$ \\
\hline
$0.85\times10^9$ & 8 & 26 & 125.2 (122.2) & 189 & 7.4 & 0.46 & 0.94 & 0.045 & $8.1\times10^{-6}$ & $3\times10^9$ & 0.13 \\
$0.85\times10^9$ & 10 & 26 & 123.5 (115.5) & 161 & 8.0 & 0.46 & 0.94 & 0.041 & $8.1\times10^{-6}$ & $3\times10^9$ & 0.13 \\
$0.85\times10^9$ & 10 & 30 & 127.2 (124.1) & 192 & 7.1 & 0.35 & 0.94 & 0.063 & $8.1\times10^{-6}$ & $2\times10^9$ & 0.12 \\
$1.0\times10^9$ & 8 & 22 & 122.9 (121.9) & 202 & 7.8 & 0.51 & 0.80 & 0.058 & $5.9\times10^{-6}$ & $6\times10^9$ & 0.12 \\
$1.0\times10^9$ & 10 & 20 & 116.9 (109.9) & 155 & 8.6 & 0.58 & 0.80 & 0.041 & $5.9\times10^{-6}$ & $8\times10^9$ & 0.13 \\
$1.0\times10^9$ & 10 & 25 & 124.5 (122.9) & 198 & 7.8 & 0.41 & 0.80 & 0.066 & $5.9\times10^{-6}$ & $4\times10^9$ & 0.12 \\
$\mathbf{1.08\times10^9}$ & \textbf{4} & \textbf{15.6} & \textbf{127.3 (126.8)} & \textbf{217} & \textbf{3.9} & \textbf{0.72} & \textbf{0.74} & \textbf{0.038} & $\mathbf{5.0\times10^{-6}}$ & $\mathbf{2\times10^{10}}$ & \textbf{0.13} \\
$1.2\times10^9$ & 8 & 17 & 117.5 (117.4) & 205 & 8.3 & 0.59 & 0.67 & 0.086 & $4.1\times10^{-6}$ & $2\times10^{10}$ & 0.12 \\
$1.2\times10^9$ & 10 & 17 & 113.6 (111.0) & 173 & 8.8 & 0.59 & 0.67 & 0.054 & $4.1\times10^{-6}$ & $2\times10^{10}$ & 0.12 \\
$1.22\times10^9$ & 10 & 16 & 111.3 (108.6) & 168 & 8.8 & 0.62 & 0.66 & 0.056 & $3.9\times10^{-6}$ & $2\times10^{10}$ & 0.12 \\
$1.3\times10^9$ & 10 & 16 & 113.1 (112.1) & 185 & 8.8 & 0.59 & 0.62 & 0.069 & $3.5\times10^{-6}$ & $3\times10^{10}$ & 0.11 \\
\end{tabular}
\end{ruledtabular}
\end{table*}

\subsection{Three right-handed neutrinos}\label{sec:n3}
Three right-handed neutrinos, one per generation, deserve a separate look.
\begin{figure}[t]
\centering
\includegraphics[width=\columnwidth]{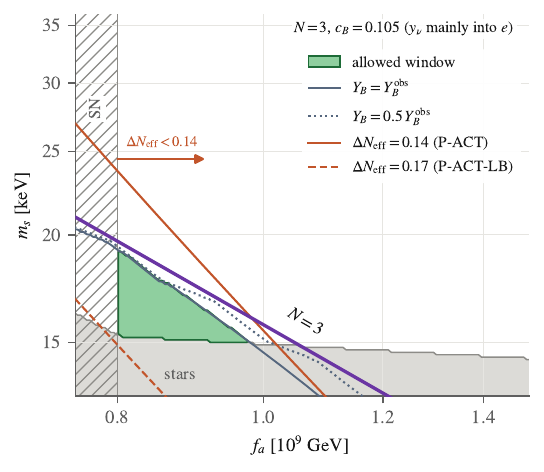}
\caption{The window for $N=3$ with $y_\nu$ mainly into $e$ ($c_B=0.105$). Lines and colours are as in Fig.~\ref{fig:nogo}(b)--(d). The whole green region lies between the P-ACT (solid orange) and P-ACT-LB (dashed orange) limits: the first excludes it, the second allows it.}
\label{fig:n3}
\end{figure}
For Yukawa couplings predominantly to the electron flavour, the observed baryon asymmetry is reproduced in a small region adjacent to the SN~1987A boundary, shown in Fig.~\ref{fig:n3}; for democratic couplings the region is smaller still.
The equilibration requirement gives a lower bound on $\sum m_\nu$ below the oscillation minimum, so it is compatible with the measured mass splittings. The more restrictive constraint is dark radiation: the minimum $\DNeff\approx0.144$ falls between the two ACT bounds discussed in Sec.~\ref{sec:pheno}.
Uncertainties in the freeze-out temperature, baryogenesis efficiency, dark-radiation yield and stellar floor are especially important for this small region.
The $N=3$ case is therefore not excluded. A stellar-evolution calculation of the red-giant bounds and more precise CMB measurements will be important for determining its viability.

\subsection{The axion and SN~1987A}\label{sec:sn}
Its large neutron coupling makes SN~1987A the sharpest test of the axion itself.
We use the bound of Ref.~\cite{Lella:2023bfb}, with the luminosity weighted by $C_n^2+0.36\,C_p^2+0.04\,C_nC_p$.
Applying it to our couplings, and including the weakening from density-dependent axion--nucleon and pion--nucleon couplings estimated in Ref.~\cite{Buschmann:2021juv}, we obtain $\fa>0.8\times10^9\GeV$. A more recent calculation of the axion couplings at finite density finds a stronger bound for KSVZ axions~\cite{Springmann:2024mjp}. A similar analysis for an axion with a large neutron coupling would test our window directly.
This sets the left edge of the window in Fig.~\ref{fig:nogo}.
Neutron-star cooling, CAST and the loop-level electron coupling are not limiting.

\section{Consistency and predictions}\label{sec:pheno}
\subsection{Dark radiation}
\begin{figure}[t]
\includegraphics[width=\columnwidth]{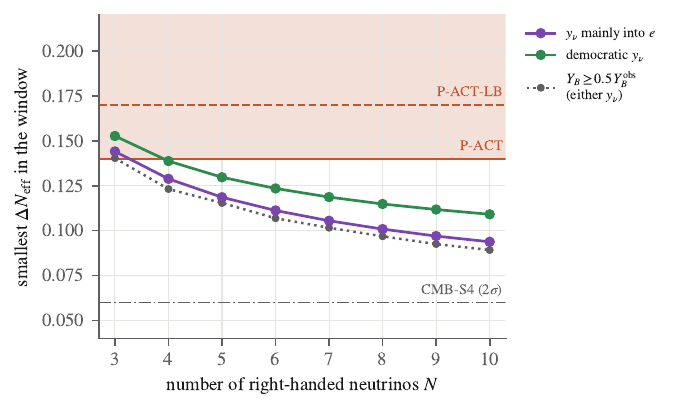}
\caption{The smallest $\DNeff$ in the allowed window (stars, SN~1987A, the cap and $Y_B\ge Y_B^{\rm obs}$ in the full evolution) versus the number $N$ of right-handed neutrinos, for $y_\nu$ mainly into $e$ (violet) and democratic $y_\nu$ (green), each with its own $c_B(N)$. Dotted: the same if the bowl supplies only half of $Y_B^{\rm obs}$, which for either flavour structure ends just below the point where the cap meets the stellar floor. $\DNeff$ includes saxion freeze-in for $u,\mu,\tau$ on $H_2$ with $\Lambda=3\GeV$, $m_2=0.5\TeV$, and $0.03$ from thermal axions. Horizontal lines: ACT DR6 95\% limits~\cite{AtacamaCosmologyTelescope:2025nti} and the CMB-S4 reach~\cite{CMB-S4:2016ple}.}
\label{fig:dneffN}
\end{figure}

The saxion is never in thermal equilibrium.
It is produced by freeze-in, mainly through its couplings to $\tau$ and $\mu$ at temperatures near their masses.
It is non-relativistic and long-lived, and decays to two axions with lifetime $\tau_s=32\pi\fa^2/m_s^3$, of order $10^{10}$~s, after BBN and before recombination.
Until then its energy density grows relative to radiation, and the axions from its decay add to the dark radiation.
Together with $0.03$ from thermal axions, the smallest $\DNeff$ in each window falls from $0.14$ for $N=3$ to $0.09$ for $N=10$ (Fig.~\ref{fig:dneffN}).
More species allow a lower $T_c$ under the cap and hence a faster rotation, so the window extends to larger $\fa$ (Eq.~\eqref{eq:thdmax}). The saxion couplings fall as $1/\fa$, so fewer saxions are produced there and $\DNeff$ is smaller.

These values are well below the Planck limit~\cite{Planck:2018vyg} but close to those of ACT DR6~\cite{AtacamaCosmologyTelescope:2025nti}: $\DNeff<0.14$ from CMB data alone (P-ACT) and $\DNeff<0.17$ when CMB lensing and DESI BAO~\cite{DESI:2025zgx} are added (P-ACT-LB).
The second limit uses more data, but DESI BAO is in mild tension with the CMB within $\Lambda$CDM, so we show both.
P-ACT requires $N\ge4$, where for democratic $y_\nu$ the case $N=4$ is marginal, while P-ACT-LB also allows $N=3$.
Our $\DNeff$ is uncertain at the 10\% level, about the gap between the two limits, and CMB-S4~\cite{CMB-S4:2016ple} will settle the question for every $N$.
Moving $\tau$ off $H_2$ lowers $\DNeff$ to about $0.05$ (Sec.~\ref{sec:disc}).

\subsection{The heavy doublet}\label{sec:hd}
\begin{figure}[t]
\centering
\includegraphics[width=\columnwidth]{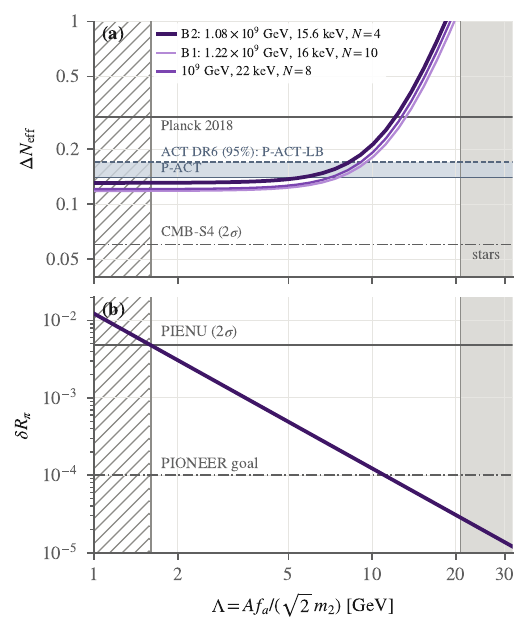}
\caption{Signals of the heavy doublet as a function of $\Lambda=A\fa/(\sqrt2m_2)$, for $u$, $\mu$, $\tau$ on $H_2$ and $m_2=0.5\TeV$.
\textbf{(a)} $\DNeff$ (saxion plus thermal axions) for the benchmark (thick) and two other points of Table~\ref{tab:bench}. For $\Lambda\lesssim5\GeV$ the direct $\tau$ coupling dominates and $\DNeff$ is independent of $\Lambda$; Higgs-mixing production grows as $\Lambda^4$ and dominates above $\Lambda\simeq10\GeV$. Blue-grey band: ACT DR6 95\% limits~\cite{AtacamaCosmologyTelescope:2025nti} (solid: P-ACT, dashed: P-ACT-LB); dash-dotted: CMB-S4 $2\sigma$.
\textbf{(b)} $\delta R_\pi$ from charged-Higgs exchange. Hatched: PIENU. Grey: red-giant bremsstrahlung on the Higgs mixing at B2, including the interference with the $u$-quark coupling (Appendix~\ref{app:stars}). PIONEER covers the whole range allowed by either ACT limit.}
\label{fig:lambda}
\end{figure}

Four considerations bound $\Lambda$ and $m_2$.
\begin{itemize}
\item \emph{Pion decays.} Charged-Higgs exchange modifies $\pi\to\mu\nu$. Defining $R_\pi=\Gamma(\pi\to e\nu)/\Gamma(\pi\to\mu\nu)$, the leading fractional shift $\delta R_\pi\equiv R_\pi/R_\pi^{\rm SM}-1$ is $2m_\pi^2m_u/[(m_u+m_d)\Lambda^2]$, independently of $m_2$ and $\fa$. PIENU~\cite{PiENu:2015seu} requires $\Lambda>1.6\GeV$.
\item \emph{Stars.} The heavy doublet mixes the saxion with the Higgs by an angle proportional to $\Lambda^2$, which couples it to electrons. RG bremsstrahlung then requires $\Lambda\lesssim21\GeV$ at B2 (Appendix~\ref{app:stars}).
\item \emph{Perturbativity.} The Lagrangian Yukawa coupling of the $\tau$ to $H_2$ is $y_\tau\simeq m_\tau m_2/(\Lambda v)$ with $v=174\GeV$. We require $y_\tau<\sqrt{4\pi}$, that is $m_2\lesssim350\,\Lambda$. The stricter condition $y_\tau<1$ corresponds to $m_2\lesssim100\,\Lambda$, but is not necessary for a perturbative expansion. At the benchmark $y_\tau\simeq1.7$, the Yukawa loop-counting factor $y_\tau^2/(16\pi^2)\simeq0.018$ is small.
\item \emph{Colliders.} $H_2$ has the quantum numbers of a left-handed slepton doublet, and the ATLAS $\tilde\tau_L$ search~\cite{ATLAS:2024fub} gives $m_2>0.43\TeV$. The resonance-search predictions are below the limits of Refs.~\cite{ATLAS:2020zms,ATLAS:2024tzc,ATLAS:2019erb} wherever $y_\tau<\sqrt{4\pi}$.
\end{itemize}
Before imposing the dark-radiation bound, these constraints leave $1.6\GeV<\Lambda\lesssim21\GeV$ at B2, subject to the collider lower bound on $m_2$ and perturbativity of the Yukawa couplings. Our benchmarks use $\Lambda=3\GeV$ and $m_2=0.5\TeV$, where $y_\tau\approx1.7$.
Above $\Lambda\approx5\GeV$ the Higgs mixing also produces saxions and raises $\DNeff$ (Fig.~\ref{fig:lambda}).
B2 is already close to the P-ACT limit from direct production. Including Higgs mixing, this limit requires $\Lambda\lesssim5.6\GeV$; for $m_2=0.5\TeV$ the corresponding minimum $y_\tau$ is about 0.9. The weaker P-ACT-LB limit requires $\Lambda\lesssim8.3\GeV$. Dark radiation therefore sets the upper bound on $\Lambda$ at B2. At B1, where fewer saxions are produced, both limits are weaker.

\subsection{Dark radiation and pion decays}
Figure~\ref{fig:lambda} shows why the two signals of the heavy doublet cannot both be small.
The direct $\tau$ coupling sets a floor on $\DNeff$ for every $\Lambda$, while $\delta R_\pi$ grows as $\Lambda$ falls. Raising $\Lambda$ to suppress the pion signal eventually raises $\DNeff$ through the Higgs mixing.
Because the dark radiation caps $\Lambda$, $\delta R_\pi\ge2\times10^{-4}$ at B2 with the P-ACT-LB limit and $\ge4\times10^{-4}$ with P-ACT, within reach of PIONEER~\cite{PIONEER:2022yag}. At B1 the signal can be somewhat smaller, but it is still above the PIONEER goal.
The stellar constraint alone would allow $\Lambda$ up to about $21\GeV$ at B2, where $\delta R_\pi\approx3\times10^{-5}$ is below the PIONEER goal. It is therefore the dark-radiation bound that keeps the pion signal within reach.

\subsection{The axion}
The axion has $m_a\approx3$--$7$~meV~\cite{GrillidiCortona:2015jxo} and a photon coupling of a few $10^{-12}\GeV^{-1}$, within reach of IAXO~\cite{Irastorza:2018dyq}.
Besides SN~1987A (Sec.~\ref{sec:sn}), its large neutron coupling makes neutron-star cooling a sensitive test.

\subsection{Model dependence of the predictions}
Table~\ref{tab:pred} separates the consequences of the mechanism and of the model from choices made for the benchmarks.
We regard the pion-decay signal as the most robust. For the assignment of both $u$ and $\mu$ to $H_2$, with the electron on $H_1$, its size depends only on $\Lambda$, and the dark-radiation constraint on $\Lambda$ gives a lower bound on the signal.
$\DNeff$ is set mainly by the placement of $\tau$ on $H_2$.

\begin{table}[t]
\caption{Predictions of the right-handed-neutrino bowl, and for each the part of the model it depends on. ``Window'' means the allowed region of Fig.~\ref{fig:nogo}, extended to $\fa\approx1.8\times10^9\GeV$ for $N=10$ with $y_\nu$ mainly into $e$.}
\label{tab:pred}
\begin{ruledtabular}
\begin{tabular}{p{0.2\columnwidth}p{0.42\columnwidth}p{0.28\columnwidth}}
Observable & Value & Rests on \\
\hline
$\delta R_\pi$ & $\ge2\times10^{-4}$ at B2 (P-ACT-LB); $\ge4\times10^{-4}$ (P-ACT); $\approx3\times10^{-5}$ at the stellar edge & $u,\mu$ on $H_2$; $e$ on $H_1$; $\Lambda$; $\DNeff$ \\
$N$ & $\ge3$ for $\DNeff<0.17$; $\ge4$ for $\DNeff<0.14$ (marginal at $N=4$ for democratic $y_\nu$) & cap, stars, $Y_B$; flavour of $y_\nu$ \\
$M_N(\fa)$ & $\approx80$--$235\GeV$ & cap, $Y_B$ \\
$m_s$, $\tau_s$ & $14$--$34\keV$; $10^9$--$8\times10^{10}$~s & window \\
$m_a$ & $3$--$7$~meV & window \\
$\DNeff$ & smallest value in the window: $0.14$ for $N=3$, $0.09$ for $N=10$ & $\tau$ on $H_2$; $N$; $\Lambda$ \\
$|g_{a\gamma\gamma}|$ & $(2.1$--$4.7)\times10^{-12}\GeV^{-1}$ & $\mathcal E/\mathcal N=-4/3$ ($u,\mu,\tau$ on $H_2$); $\fa$ \\
$\sum m_\nu$ & $\gtrsim0.02$--$0.09$~eV, depending on $N$, $\fa$ and $m_s$ & equilibration of the $N$'s; seesaw without cancellations \\
\end{tabular}
\end{ruledtabular}
\end{table}

\section{Discussion}\label{sec:disc}
The tension between axiogenesis and kinetic misalignment need not be resolved by reducing the PQ charge after baryogenesis. A field rotating close to the origin can generate the required baryon asymmetry with the charge yield already fixed by the dark matter. For a thermal particle source, however, this shifts the problem to the radial mode of the PQ field: the same particles that maintain the bowl also constrain the saxion mass through their zero-temperature contributions to the potential. At $\fa\sim10^9\GeV$, this leads to a light saxion whose coupling to nucleons is constrained by stellar cooling. This connection is more general than the particular right-handed-neutrino model developed here, whereas the predicted dark radiation and pion-decay signal depend on its fermion and Higgs-sector assignments.

The stellar constraints can be accommodated by increasing the number of thermal species, since the fermionic cap grows as $\sqrt N$. In the model studied here, three right-handed neutrinos leave a small region compatible with the weaker ACT bound, while four are sufficient for the tighter bound, though only marginally if $y_\nu$ is democratic. With more species the constraints relax together, and the window becomes much wider without cancellations in the seesaw. The same neutrinos connect the bowl to the light-neutrino masses. They contribute a thermal mass only if they are present in the plasma, and they are produced through $y_\nu$, at a rate $\Gamma\propto y_\nu^2T$. Requiring this rate to exceed the Hubble rate a few times over before $\Tst$ sets a minimum $y_\nu^2$. The bowl fixes $M_N$ at the electroweak scale, so the seesaw relation $m_\nu\sim y_\nu^2v^2/M_N$ turns this into a minimum light-neutrino mass, which comes out comparable to the oscillation scale. This holds if the contributions of the different $N_k$ to $m_\nu$ do not cancel. The required lower bound on $\sum m_\nu$ is compatible with the oscillation minimum and, over most of the window, with the DESI bound~\cite{DESI:2025zgx}. This relation is not necessary for the bowl mechanism itself. For instance, an approximately conserved lepton number with pseudo-Dirac pairs of right-handed neutrinos would permit larger Yukawa couplings without increasing $m_\nu$. Appendix~\ref{app:charges} gives an explicit $N=8$ texture at the oscillation minimum.

The choice of fermions coupled to $H_2$ is another source of model dependence. Removing $\tau$ from the heavy doublet reduces $\DNeff$ to about $0.05$ and restores the sensitivity of the $H/A\to\mu\mu$ collider searches: with $\tau$ on $H_2$ almost all $H$ and $A$ decay to $\tau\tau$, and the dimuon fraction is only about $0.4\%$ (Appendix~\ref{app:hd}). At the same time, it reduces $c_B$ so that a viable region survives only when $y_\nu$ couples predominantly to $e$ or $\tau$.

The bowl mechanism takes the initial rotation as given. The adiabatic evolution studied here establishes that a nearly circular orbit remains stable, and a complete model should also explain how the charge and the small radial excitation are generated. In the minimal-seesaw regime the orbit has to be close to circular. A kick from a single operator has to happen early to preserve the axion quality, and the rotation can then fragment before the electroweak epoch, so the resulting radial motion has to be damped. The right-handed neutrinos can provide this damping if their Yukawa couplings are larger than the minimal ones. Alternatively, the charge can have a different source. Appendix~\ref{app:init} derives the conditions and discusses both directions.

We expect a saxion mass scale of order $T_{\rm EW}^2/\fa$, where $T_{\rm EW}$ is the electroweak scale, to be relevant more generally to mechanisms that maintain the PQ field near the origin until the electroweak epoch. The reason is the same in the two cases we studied. The mass that holds the field comes from a coupling of $P$ to the plasma or to the Higgs, which is limited because it also acts at $r=\fa$. If it is too large, the plasma particles become much heavier than $T_{\rm EW}$ in the vacuum and their loops dominate the potential, or the Higgs mass is shifted above $T_{\rm EW}$. The coupling can therefore be at most of order $T_{\rm EW}/\fa$, and the curvature it gives is of order $(T_{\rm EW}/\fa)^2\,T_{\rm EW}^2$. Our derivation of the bound, however, is restricted to the perturbative particle sources considered here. The use of thermal masses to hold a field near the origin has a precedent in Affleck--Dine baryogenesis after thermal inflation~\cite{Affleck:1984fy,Stewart:1996ai}; a related positive-thermal-mass PQ phase with a light radial mode appears in Ref.~\cite{Yin:2024txg}.

Several independent measurements can test the remaining parameter space. A more precise SN~1987A constraint for an axion with a large neutron coupling, or a full stellar-evolution calculation of red-giant emission near $m_s\simeq15\keV$, would help establish whether the stellar window remains open. For our $u,\mu,\tau$ heavy-doublet assignment, a limit $\DNeff<0.1$ or improved pion-decay measurements at the $10^{-4}$ level would probe the predicted signals. These latter tests depend on the particle content rather than solely on the existence of the bowl.

The rotation studied here may also be relevant for magnetogenesis. In the symmetric phase, fermion asymmetries and hypermagnetic fields evolve together through the hypercharge anomaly and the chiral magnetic and vortical effects~\cite{RostamZadeh:2015xnd,RostamZadeh:2016bgf,RostamZadeh:2018zxj,Abbaslu:2019yiy,Abbaslu:2020xfn,Elahi:2020pxl,Elahi:2021pug,Abbaslu:2021zop,Abbaslu:2023fps}. We have neglected hypermagnetic fields in the network for $c_B$. It would be interesting to explore in future work whether the asymmetries sourced by the rotation can amplify such fields, and how this would affect the final baryon asymmetry.

\section{Conclusions}\label{sec:concl}
We have shown how a single axion rotation can account for both the baryon asymmetry and the dark matter at $\fa\sim10^9\GeV$. A thermal contribution to the PQ potential maintains a small orbit through electroweak sphaleron freeze-out, allowing a large angular velocity at fixed, comparatively small PQ charge. The subsequent expansion of the orbit conserves the charge required for kinetic misalignment, without invoking an additional sector to dissipate rotational energy. This evolution assumes that the initial rotation is sufficiently circular and has not fragmented. We have derived the conditions that the origin of the rotation has to satisfy in the right-handed-neutrino bowl, and leave an explicit construction to future work.

If the bowl is made by weakly coupled particles in the plasma, it can last through freeze-out only if the saxion is light. At $\fa\sim10^9\GeV$ and for a few species the upper bound is of order $10\keV$. The QCD anomaly gives such a saxion a minimum coupling to nucleons, and stellar cooling then excludes bowls with one or two species, if the rotation is to explain both the baryon asymmetry and the dark matter. A viable region around $\fa\simeq10^9\GeV$ opens for a few right-handed neutrinos of electroweak-scale mass. In a seesaw without cancellations, their equilibration requirement implies light-neutrino masses of the observed order.

With $u$, $\mu$ and $\tau$ coupled to the heavy Higgs doublet, the model predicts extra dark radiation, a meV axion with a large neutron coupling and a violation of lepton universality in pion decays. CMB-S4, cosmological neutrino-mass measurements, IAXO, improved supernova analyses and PIONEER offer complementary tests of this realisation of the mechanism.

\begin{acknowledgments}
We acknowledge using Claude (Anthropic) to check the numerical code, cross-check calculations, prepare the figures, and polish the manuscript. The authors directed this work, verified the results, and take full responsibility for the content. F.E. acknowledges support by the Cluster of Excellence ``PRISMA$^{++}$'' funded by the German Research Foundation (DFG) within the German Excellence Strategy (Project No. 390831469).
\end{acknowledgments}

\appendix
\section{Field content and PQ charges}\label{app:charges}
We use left-handed Weyl fields and two Higgs doublets $H_1$, $H_2$ with hypercharge $+\frac12$, coupled to $P$ through $A\,P\,H_1^\dagger H_2$.
The Yukawa couplings are
\begin{equation}
\begin{aligned}
\mathcal L\supset{}&-y^u_{i1}\,Q_iu^c_1H_2-y^u_{ia}\,Q_iu^c_aH_1-y^d_{ij}\,Q_id^c_jH_1^\dagger\\
&-y^e_{i1}\,L_ie^c_1H_1^\dagger-y^e_{i\alpha}\,L_ie^c_\alpha H_2^\dagger-y_\nu^{ik}L_iH_1N_k\\
&-\frac{y_k}{2}\,P\,N_kN_k+\mathrm{h.c.},
\end{aligned}
\end{equation}
with $a=2,3$ (charm and top), $\alpha=2,3$ ($\mu$ and $\tau$) and $k=1,\dots,N$.
Table~\ref{tab:charges} lists the PQ charges, for which every term above is neutral. Such charges are never unique, because a multiple of any other conserved charge can be added to them. We use this freedom as follows. The hypercharge part is fixed by requiring that the axion does not mix with the longitudinal $Z$ boson. For $v_2\ll v_1$ the $Z$ mass comes almost entirely from $H_1$, so this means $X_{H_1}=0$, up to corrections of order $v_2^2/v^2\simeq\Lambda^2/m_2^2\lesssim4\times10^{-4}$. The lepton charges are not free: the term $P\,N_kN_k$ requires $X_N=-\frac12$, and the neutrino Yukawa coupling then requires $X_L=\frac12$. Baryon number can still be added, but it changes neither the colour nor the electromagnetic anomaly, and we set $X_Q=0$.

\begin{table}[h]
\caption{PQ charges $X$ ($X_P=1$, heavy-$H_2$ limit). All three $Q_i$ and $L_i$ carry the same charge.}
\label{tab:charges}
\begin{ruledtabular}
\begin{tabular}{lcccccccccc}
 & $P$ & $H_1$ & $H_2$ & $Q$ & $u^c_1$ & $u^c_{2,3}$ & $d^c$ & $L$ & $e^c_1$ & $e^c_{2,3}$ \\
\hline
$X$ & 1 & 0 & $-1$ & 0 & 1 & 0 & 0 & $\frac12$ & $-\frac12$ & $-\frac32$ \\
\end{tabular}
\end{ruledtabular}
\end{table}

\emph{Anomalies.}
Each coloured Weyl fermion contributes half its PQ charge to the colour anomaly coefficient $\mathcal N$. Only $u^c_1$ has a nonzero charge, so $\mathcal N=\frac12$ and $N_{\rm DW}=1$.

The electromagnetic anomaly is the sum of the PQ charges weighted by the squared electric charges,
\begin{equation}
\mathcal{E}=\underbrace{3\cdot\tfrac49\cdot1}_{u^c_1}+\underbrace{3\cdot\tfrac12}_{e_L,\mu_L,\tau_L}+\underbrace{\big(-\tfrac12\big)}_{e^c_1}+\underbrace{2\big(-\tfrac32\big)}_{e^c_{2,3}}=-\tfrac23,
\end{equation}%
so $\mathcal E/\mathcal N=-4/3$. With $\mu$ alone on $H_2$, $\mathcal E=\frac13$ and $\mathcal E/\mathcal N=\frac23$.
The axion couples to each quark in proportion to the PQ charge of that quark, which gives $C_u=1$ and $C_d=C_s=0$. The axion--nucleon couplings follow after including the axion--pion mixing and the quark spin content of the nucleon~\cite{GrillidiCortona:2015jxo}: $C_p\simeq+0.41$ and $C_n\simeq-0.41$.

\emph{The heavy doublet.}
For $m_2\gg v$ the doublet $H_2$ is too heavy to move independently at low energies. The trilinear term then ties it to the other two fields, $H_2\simeq(A^*/m_2^2)\,P^*H_1$, up to a sign that depends on convention. Its expectation value is therefore proportional to $|P|$, and so are the masses of the fermions that couple to it. At $r=\fa$ it is $v_2=(\Lambda/m_2)\,v_1$ with $\Lambda\equiv A\fa/(\sqrt2m_2)$, that is, $\tan\beta=m_2/\Lambda$. Since $v_2$ is small, these fermions need larger Yukawa couplings than in the Standard Model, $y^u_{11}=m_u/v_2\simeq m_u\tan\beta/v$ and $y^e_{\alpha\alpha}\simeq m_\alpha\tan\beta/v$. Here and throughout the paper $v=174\GeV$.
The same exchange gives a coupling between $P$ and the Higgs, the Higgs portal $-\lambda_{HP}|P|^2|H_1|^2$ with $\lambda_{HP}=2\Lambda^2/\fa^2$. It changes the curvature of the bowl by at most a few per cent of $m_0^2$ for $\Lambda\lesssim10\GeV$.

\emph{Neutrinos.}
The Majorana masses are $M_{N_k}=y_kr/\sqrt2$. All $N$ species must be produced if all are to contribute to the thermal mass, and for this the $y_k$ must not be exactly equal. The reason is that $y_\nu$ has only three rows, one for each lepton doublet, so it couples the doublets to at most three combinations of the $N_k$. If all $y_k$ were equal, the other $N-3$ combinations would be mass eigenstates without any coupling to the Standard Model, and they would never be produced. If the $y_k$ differ, each mass eigenstate has its own coupling, $h_k^2=\sum_\alpha|y_\nu^{\alpha k}|^2$, and is produced at the rate $\Gamma_k=c_R\,h_k^2T$, with $c_R\approx0.012$ (Appendix~\ref{app:cap}). We write $K_k$ for the value of $\Gamma_k/H$ at $T=130\GeV$, as in Sec.~\ref{sec:window}.

Very small differences are enough. The $N_k$ behave as separate particles if they oscillate into each other faster than they are produced, $\Delta M^2/2E\gg\Gamma_k$. At B2, where $M_N(\Tst)\approx6.9\GeV$ and $\Gamma_k\sim10^{-13}\GeV$, this requires only $\Delta M/M\gg10^{-12}$, so splittings at the per-cent level are more than sufficient. They hardly affect the cap, in which $N$ is replaced by $N_{\rm eff}=(\sum_ky_k^2)^2/\sum_ky_k^4$. For $N=8$ and splittings of $\pm1\%$, $N_{\rm eff}=7.999$.

The light neutrinos get the seesaw masses $m_\nu\simeq v^2y_\nu M_N^{-1}y_\nu^T$. The couplings that reproduce the measured masses and mixing can be written as $y_\nu\simeq v^{-1}U\sqrt{D_\nu}\,R\sqrt{M_N}$~\cite{Casas:2001sr}, where $U$ is the lepton mixing matrix, $D_\nu$ contains the light masses $m_i$, and $R$ is a $3\times N$ matrix with $RR^T=1$ that contains everything oscillation data do not fix. The coupling of each $N_k$ is then given by $v^2h_k^2/M_{N_k}\simeq\sum_im_i|R_{ik}|^2$. If $R$ is real, which we call a minimal seesaw, the contributions of the $N_k$ do not cancel, and summing over $k$ gives $\sum m_\nu\simeq\sum_kh_k^2v^2/M_{N_k}$. Faster production then means heavier light neutrinos, and the equilibration requirement of Appendix~\ref{app:cap} becomes $\sum m_\nu\gtrsim0.02$--$0.09$~eV, from $N=3$ to $N=10$. If $R$ is complex, the contributions can cancel. The $h_k$ can then be larger for the same $\sum m_\nu$, but such cancellations are natural only if lepton number is approximately conserved.

We have checked that a suitable $y_\nu$ without cancellations exists for the point $\fa=10^9\GeV$, $N=8$, $m_s=22\keV$ of Table~\ref{tab:bench}. Take $M_{N_k}(\fa)=216\GeV$ with $\pm1\%$ splittings, normal ordering with $m_1=0$, and three rows of the $8\times8$ Hadamard matrix as a real $R$.
With this choice every column has the same weight, $\sum m_\nu/8$. The texture reproduces $\Delta m^2_{21}$ and $\Delta m^2_{31}$, with $\sum m_\nu=0.0588$~eV, and gives $K_k=3.46$--$3.53$ for all eight states, at the required $K_{\rm min}=3.46$.
The flavour content of $\sum_k|y_\nu^{\alpha k}|^2$ is $e:\mu:\tau=0.06:0.46:0.48$, between the democratic and $\mu$-dominated columns of Table~\ref{tab:cB}, so $c_B\simeq0.064$--$0.069$.
A complex $R$ with the same light spectrum gives $K_k=5$--$50$.

\emph{Flavour.}
The PQ symmetry does not distinguish between the three $L_i$, so $H_2$ can couple to all of them, and similarly to all $Q_i$. The couplings of $H_1$ and $H_2$ need not be diagonal in the same basis, and the exchange of $H_2$ can then change flavour. We estimate how strongly the two must be aligned.

The right-handed field $e^c_1$ couples only to $H_1$, and $e^c_{2,3}$ only to $H_2$. In the mass basis the $H_2$ couplings are
\begin{equation}
\hat Y^\ell=\frac{\mathrm{diag}(m_\ell)}{v_2}\big(1-V^\dagger\Pi_1V\big),\qquad
\hat Y^u=\frac{\mathrm{diag}(m_u)}{v_2}\,V_u^\dagger\Pi_1V_u,
\end{equation}
where $V$ ($V_u$) rotates the right-handed fields to the mass basis and $\Pi_1$ selects $e^c_1$ ($u^c_1$). The misalignment is described by one number in each sector. For leptons it is $c_\ell$, the cosine of the angle between the vectors $y^e_{i1}$ and $y^e_{i2}$ in the space of the three $L_i$; for quarks it is $c_q$, defined in the same way from $y^u_{i1}$ and $y^u_{i2}$. Perfect alignment is $c_\ell=c_q=0$, and couplings without any structure would have $c_\ell,c_q\sim1$. The rotation angles are then $V_{1\mu}\simeq c_\ell m_e/m_\mu$ and $V_{u,1c}\simeq c_qm_u/m_c$, and the largest flavour-changing couplings are
\begin{equation}
\hat Y_{\mu_Le_R}\simeq c_\ell\,\frac{m_e\tan\beta}{v},\qquad \hat Y_{c_Lu_R}\simeq c_q\,\frac{m_u\tan\beta}{v}.
\end{equation}

The PQ symmetry also forbids the term $(H_1^\dagger H_2)^2$, which would split the masses of the two neutral components $H$ and $A$ of $H_2$. With equal masses, their contributions cancel in the operators that contain the same $H_2$ coupling twice, and only those that combine a coupling with a conjugate one survive. Three processes remain relevant:
\begin{itemize}
\item \emph{$\mu\to e$ conversion.} A muon bound in an atom can turn into an electron by exchanging $H$ with the nucleus. $H$ exchange between $\hat Y_{\mu_Le_R}$ and the $u$ coupling gives a coherent scalar operator with coefficient $c_\ell m_em_u/(2v^2\Lambda^2)$; the $m_u$ dependence cancels against the nucleon matrix element. With the overlap integrals of Ref.~\cite{Kitano:2002mt}, $\mathrm{BR}(\mu\,\mathrm{Au}\to e\,\mathrm{Au})=3.8\times10^{-11}c_\ell^2\,(3.1\GeV/\Lambda)^4$. The SINDRUM~II limit, $7\times10^{-13}$~\cite{SINDRUMII:2006dvw}, requires $c_\ell<0.14$ at $\Lambda=3.1\GeV$ and $c_\ell<0.9$ at $8\GeV$.
\item \emph{$\mu\to e\gamma$.} The same coupling allows a muon to decay into an electron and a photon through a loop. The leading contribution is a Barr--Zee diagram~\cite{Barr:1990vd} with a $\tau$ loop. For degenerate $H$ and $A$ the two contributions largely cancel, leaving $\mathrm{BR}\approx1.0\times10^{-12}c_\ell^2$ at $\Lambda=3.1\GeV$ (without the cancellation, $1.7\times10^{-10}c_\ell^2$). MEG~II, $1.5\times10^{-13}$~\cite{MEGII:2025gzr}, requires $c_\ell\lesssim0.4$.
\item \emph{Charm.} In the quark sector $H_2$ exchange lets a $D^0$ decay to muons or mix with its antiparticle. $D^0\to\mu^+\mu^-$ through $\hat Y_{c_Lu_R}$ and the muon coupling gives $\mathrm{BR}\approx3\times10^{-10}c_q^2$ at $\Lambda=3.1\GeV$, below the LHCb limit $3.1\times10^{-9}$~\cite{LHCb:2022jaa} for $\Lambda\gtrsim1.7\GeV$. $D$--$\bar D$ mixing receives only the left--right operator, $C_4\simeq c_q^2m_u^3/(m_cv^2\Lambda^2)\lesssim4\times10^{-14}\GeV^{-2}$, at or below the bound of Ref.~\cite{UTfit:2007eik}.
\end{itemize}
If the couplings had no structure, $c_\ell\sim1$, $\mu\to e$ conversion would exclude $\Lambda\lesssim8\GeV$, which covers most of the allowed range. We therefore assume that they are aligned, $c_\ell=c_q=0$. This assumption is stable under quantum corrections. For $c_\ell=0$ the charged-lepton Yukawa couplings conserve electron number, and only $y_\nu$ breaks it. Loops then generate at most $c_\ell\sim(y_\nu y_\nu^\dagger)_{e\mu}/16\pi^2\lesssim10^{-15}$. The observed neutrino mixing comes from $y_\nu$ and $M_N$ and does not require misaligned charged leptons. In the quark sector the alignment is broken only by the down-type Yukawa couplings, and running from the Planck scale to $m_2$ gives $c_q\sim(y_b^2V_{ub}V_{cb}/16\pi^2)\ln(M_{\rm Pl}/m_2)\sim10^{-8}$.
Mu2e~\cite{Mu2e:2014fns} will probe misalignment down to $c_\ell\sim10^{-3}$--$10^{-2}$.

\section{The $c_B$ network}\label{app:cB}
\emph{Species and susceptibilities.}
We track the chemical potentials of $u_L,d_L,u_R,d_R,\nu,e_L,e_R$ for three generations, the Higgs components and $W^+$, and one effective species $N$ with $g=N$.
Number densities are $n_i=\chi_i\mu_iT^2$ with $\chi_i=g_ik(m_i/T)/6$, where $k$ describes how the response to a chemical potential falls when the particle is heavy, $k_{F,B}(x)=(6/\pi^2)\int_0^\infty dz\,z^2\,e^{E}/(e^{E}\pm1)^2$ with $E=\sqrt{z^2+x^2}$, so that $k_F(0)=1$ and $k_B(0)=2$; we keep the masses of the top and of the $W$ at $\Tst$ ($m/T=0.73$, $0.36$).

\emph{Reactions.}
Each reaction $r$ has an affinity $\Delta_r=a_r\cdot\mu-q_r\thd$, where $a_r$ lists the species it changes and $q_r$ is the PQ charge of its amplitude.
Gauge and CKM interactions and, in the broken phase, absorption by the Higgs condensate are fast and impose $\Delta_r=0$.
Yukawa interactions relax at $\Gamma/T\simeq3\times10^{-2}y^2$ (quarks) and $10^{-2}y^2$ (leptons). The fermions on $H_2$ need one change. After $H_2$ is integrated out, $H_2\propto P^*H_1$ (Appendix~\ref{app:charges}), so their effective Yukawa coupling to $H_1$ is proportional to the field radius. It equals the usual value $m_f/v_1\simeq m_f/v$ at $r=\fa$ and is smaller by $r/\fa$ in the bowl, so we replace $y\to y\,r/\fa$ in their rates, with $r/\fa$ of a few per cent. The rates drop by three orders of magnitude but stay above $H$, by a factor of order ten even for the up quark, which is the slowest. The suppression is therefore not what sets $c_B$: without it, $c_B$ changes by at most about $3\%$.
The strong sphaleron runs at $\Gamma/T\simeq270\,\alpha_s^5$.
The electroweak sphaleron is the only process that changes $B$, and $Y_B^{\rm eq}$ is defined by the quasi-steady state in which its affinity vanishes.
For the right-handed neutrinos we add $N\leftrightarrow\nu_iH^0$ at $\Gamma_\nu/H=2$, distributed over flavours according to the texture of $y_\nu$, and the Majorana helicity flip. The mass term $\frac12y_kPN_kN_k$ allows a right-handed neutrino to turn into its antiparticle. The process changes the $N$ number by two units and exchanges one unit of PQ charge with the rotating field, which we write as $NN\leftrightarrow$ condensate. Its affinity is $2\mu_N-q\,\thd$. The sign $q=\pm1$ says whether the Majorana mass rotates with or against the phase of the charged-lepton masses. For the charges of Table~\ref{tab:charges} the $\mu$, $\tau$ and Majorana masses are all proportional to $P$, which in our convention is $q=-1$; $q=+1$ would correspond to a Majorana mass proportional to $P^*$.

\emph{Steady state.}
The slow reactions satisfy $\sum_r\Gamma_r a_r\Delta_r+\sum_f\lambda_fa_f=0$, where the $\lambda_f$ are the fluxes through fast reactions.
These equations fix the chemical potentials only up to the charges that no reaction changes. A combination of species is conserved if it is orthogonal to every $a_r$, so we find all such combinations as the null space of the reaction vectors and set their values to zero. Electric charge must vanish because the plasma is neutral. Setting $B-L=0$ is an assumption about the initial state: no asymmetry was present before the rotation. The electroweak sphalerons conserve $B-L$, so a primordial $B-L$ would add a separate contribution to $Y_B$.
Together these conditions form a linear system for the $\mu_i$ and the $\lambda_f$. It has two numerical difficulties: the rates span fourteen orders of magnitude, so small terms are lost in ordinary double precision, and some of the fast reactions are linear combinations of others, so the matrix is singular. We therefore work with 60 digits and solve by singular-value decomposition, discarding the directions with zero singular value. These correspond to redundant fluxes $\lambda_f$ and do not affect the $\mu_i$.
As a check, with $\thd=0$ and all Yukawas in equilibrium the network gives back the familiar values $B/(B-L)=28/79$ in the symmetric phase and $12/37$ in the broken phase.

\emph{Why quarks alone do not work.}
With the phase only on quark Yukawas, the PQ-charged Yukawa and the strong sphaleron form a closed loop whose net PQ charge is the colour anomaly.
The steady state then carries a chiral current that the strong sphaleron relaxes, and the electroweak sphaleron sees no net bias: $c_B\approx0$.
With strong sphalerons switched off the same placement gives $c_B=0.32$.
Leptons do not have such a short circuit, and each lepton on $H_2$ contributes $c_B\simeq0.049$.

\emph{The Majorana flip (partial lepton-number violation).}
The flip is the only reaction in the network that changes $B-L$. A steady-state calculation assumes that every reaction has had time to act, so it puts the flip in equilibrium however slow it is. For $q=-1$ this would lower $c_B$ to about $0.03$ if $y_\nu$ points to the electron, and make it negative for democratic $y_\nu$; for the opposite sign, $q=+1$, it would raise it to $0.1$--$0.3$.
The physical rate, however, is far below $H$: the flip needs a Majorana mass insertion in a $y_\nu$ collision, so $\Gamma_{\rm flip}/H\simeq(\Gamma_\nu/H)(M_N/3T)^2\approx10^{-4}$--$10^{-3}$.
Here $\Gamma_\nu$ is the rate of $y_\nu$ collisions, and $(M_N/3T)^2$ estimates the probability that a neutrino of typical energy $E\simeq3T$ has the wrong helicity. 
We therefore follow it in time. All other reactions are fast and stay balanced, so the state of the plasma is described by a single number, $\xi$, defined by $2\mu_N=\xi\thd$. Both $B$ and $L-B\equiv X(\xi)$ are linear in $\xi$. The starting point $\xi_0$ is fixed by $X(\xi_0)=0$, and the flip is balanced at $\xi=q$. In between, its affinity is $(\xi-q)\thd$, so $\xi$ relaxes exponentially,
\begin{equation*}
\xi=q+(\xi_0-q)\,e^{-\kappa},\qquad \kappa=\frac{2\,\Gamma_{\rm flip}/H}{dX/d\xi},
\end{equation*}
where the factor of two is the change of $L$ per flip, and $dX/d\xi=1.33$ ($N=6$) and $1.66$ ($N=10$) for democratic $y_\nu$. Here $\Gamma_{\rm flip}/H$ is taken at $\Tst$. This slightly overestimates the strength integrated over time, because $M_N/T$ is smaller at earlier times.

For $\kappa\ll1$ the shift of $c_B$ is $\kappa$ times the distance to its equilibrium value. In the range of rates above it is at most about $1\%$. At $\Gamma_{\rm flip}/H=3\times10^{-3}$, which allows for a factor of three in the rate, it reaches $3\%$, and we quote this as the upper limit. For $q=-1$ the shift is a reduction. It is not included in Table~\ref{tab:cB}.

\section{The one-loop cap}\label{app:cap}
\emph{Potential.}
Section~\ref{sec:cap} gives the main steps of the cap. Here we derive the ingredients used there, starting from $V=-\frac12\mu_0^2r^2+\frac14\lambda_0r^4+V_{\rm CW}+V_T$. The Coleman--Weinberg term $V_{\rm CW}$ is written there in the $\overline{\rm MS}$ scheme; its factor $2N$ counts the two helicities of each Weyl fermion, and its sign is that of a fermion loop. The full thermal potential is
\begin{equation}
\begin{aligned}
V_T&=\frac{2NT^4}{2\pi^2}J_F\Big(\frac{M^2}{T^2}\Big),\\
J_F(x)&=-\int_0^\infty dk\,k^2\ln\!\big(1+e^{-\sqrt{k^2+x}}\big).
\end{aligned}
\end{equation}%
In the bowl phase $M(r)\ll T$, and $J_F(x)\simeq-7\pi^4/360+\pi^2x/24$ gives $\partial_r^2V_T|_0=Ny^2T^2/24$ exactly at one loop.

\emph{Renormalisation.}
We fix $\mu_0^2$ and $\lambda_0$ by the vacuum conditions $V'(\fa)=0$ and $V''(\fa)=m_s^2$ at $T=0$.
Writing $V_{\rm CW}=-c\,r^4[\ln(r^2/\fa^2)+a]$ with $c=Ny^4/(128\pi^2)$ and $a=\ln(y^2\fa^2/2\mu^2)-\frac32$, the first condition gives $\mu_0^2=\lambda_0\fa^2-(4a+2)c\fa^2$ and the second $m_s^2=2\mu_0^2-8c\fa^2$, so that
\begin{equation}
\mu_0^2=\frac{m_s^2}{2}+4c\fa^2=\frac{m_s^2}{2}+\frac{Ny^4\fa^2}{32\pi^2}.
\end{equation}
The constant $a$, which contains both $\mu$ and the scheme, has dropped out: a change of $\mu$ is absorbed in $\lambda_0$, once $\fa$ and $m_s$ are held fixed.
This is the $\mu_0^2$ that enters Eq.~\eqref{eq:capcond}.

\emph{Position of the maximum.}
The coupling $y_{\rm opt}$ that maximises $m_s$ corresponds to $M(\fa)=y_{\rm opt}\fa/\sqrt2=(\pi/\sqrt3)\,T_c\approx1.8\,T_c$. B2 has $M_N(\fa)=217\GeV=1.7\,T_c$ and is close to it.

\emph{Validity.}
Because the couplings are tiny ($y\sim3\times10^{-7}$), each further loop with a $P$ or $N$ exchange costs a factor $y^2/16\pi^2\approx5\times10^{-16}$. The self-coupling, $\lambda\sim10^{-28}$, is smaller still, and the singlet $N$'s have no gauge corrections.
The high-temperature expansion is used only at the origin, where it is exact; the full $J_F$ enters the orbit evolution of Sec.~\ref{sec:bowl}.

\emph{Partially equilibrated $N$'s.}
So far we have assumed that the $N$'s are fully in equilibrium. They are produced only through $y_\nu$, however, and if this is slow there are fewer of them than in equilibrium and the bowl is shallower. We now include this.

The production rate per particle is $\Gamma\simeq c_R\,y_\nu^2\,T$, with $c_R\approx0.012$ from the symmetric-phase rate of Ref.~\cite{Besak:2012qm} divided by the equilibrium density. Let $F$ be the ratio of the $N$ density to its equilibrium value. While the $N$'s are relativistic it obeys $dF/dt=\Gamma\,(1-F)$, or, with $dt=-dT/(HT)$,
\begin{equation*}
\frac{dF}{dT}=-\frac{\Gamma}{H}\,\frac{1-F}{T},\qquad \frac{\Gamma}{H}=K\,\frac{T_{\rm ref}}{T}.
\end{equation*}
The last relation holds because $\Gamma\propto T$ and $H\propto T^2$. Here $K$ is the ratio introduced in Sec.~\ref{sec:window}, the value of $\Gamma/H$ at the reference temperature $T_{\rm ref}=130\GeV\simeq\Tst$. Starting from an empty population at high temperature, the solution is
\begin{equation}
F(T)=1-\exp\!\big(-K\,T_{\rm ref}/T\big),\qquad K\equiv\Gamma/H\big|_{T_{\rm ref}=130\GeV}.
\end{equation}
Each mass eigenstate $N_k$ fills through its own column of $y_\nu$ (Appendix~\ref{app:charges}). We take a common $K$ for all $k$, so the weakest-coupled state sets the requirement.

The thermal mass, $\rho_N$ and $p_N$ are integrals over the momentum distribution of the $N$'s in the plasma, so all three are multiplied by $F$. The Coleman--Weinberg term is a vacuum loop. It depends on the mass $M(r)$ and is the same whether the plasma contains $N$'s or not, so it is not reduced. Equation~\eqref{eq:capcond} then becomes
\begin{equation*}
m_s^2=F(T_c)\,\frac{NuT_c^2}{12}-\frac{Nu^2\fa^2}{16\pi^2}.
\end{equation*}
The maximum moves to $u=2\pi^2F(T_c)\,T_c^2/(3\fa^2)$, and the cap becomes $m_s\le(\pi/6)\,F(T_c)\sqrt N\,T_c^2/\fa$, linear in $F$.

We rerun the full evolution with $F(T)$ and find, for each point of Table~\ref{tab:bench}, the smallest $K$ that still reproduces $Y_B$.
We find $K_{\rm min}\approx1.8$--$4.9$, that is, $F(\Tst)\approx0.82$--$0.99$. This treats the filling as independent of momentum. Slow and fast $N$'s are in fact produced at different rates, and a momentum-dependent treatment changes $K_{\rm min}$ at the $20\%$ level.
The closer a point is to its cap, the fuller the population must be. Points with $N=10$ that lie well below the cap work with $82\%$ of the equilibrium abundance at $\Tst$, B1 needs at least $90\%$, and B2, which sits close to its cap, needs $99\%$ ($K_{\rm min}=4.6$).
In a minimal seesaw $K$ fixes $\sum m_\nu$, giving the column of Table~\ref{tab:bench}: $0.038$--$0.086$~eV, with $0.038$~eV at B2 and $0.056$~eV at B1.
The rate coefficient is uncertain by about a factor of two, and $\sum m_\nu^{\rm min}\propto1/c_R$. Rates in the broken phase are larger~\cite{Ghiglieri:2016xye}, so the symmetric-phase value is conservative.
A partial $N$ population also weakens the lepton-number reservoir in the $c_B$ network, which raises $c_B$ towards 0.0975; keeping $c_B=0.064$ is conservative.

\emph{Bosons.}
For $n$ real scalars with $\frac\kappa2|P|^2S^2$, $M_S^2=\kappa r^2/2$, the thermal curvature is $n\kappa T^2/24$ and the Coleman--Weinberg term has the opposite sign, $V_{\rm CW}=+(n/64\pi^2)M_S^4[\ln(M_S^2/\mu^2)-\frac32]$. The vacuum conditions then give $\mu_0^2=m_s^2/2-n\kappa^2\fa^2/(64\pi^2)$: the loop reduces the outward pull, so there is no cap of the form~\eqref{eq:cap}.
If $M_S(\fa)\gg T_c$, however, the $S$ population is Boltzmann-suppressed at large $r$, a broken minimum coexists with the bowl orbit, and the field jumps to $r\sim\fa$.
The jump leaves a radial oscillation with $\rho_s\sim m_s^2\fa^2/8$ that is not damped and overcloses the Universe.
The treatment of the $S$ mass in the plasma matters here. For a light boson the thermal potential contains a cubic term, $-nTM_S^3/(12\pi)$, from modes with zero Matsubara frequency, and this term favours a jump. If $S$ has couplings of order one to itself or to the Higgs, these give it a thermal mass, $M_S^2\to M_S^2+\Pi$ with $\Pi\propto T^2$. Resumming this mass (the daisy diagrams) screens the zero modes and removes the cubic behaviour near the origin. We assume such couplings and use $\Pi=0.1\,T^2$ in the thermal function only. Without screening the transition would be more abrupt, so this choice favours the bosonic bowl.
Requiring a single orbit at every $T$ gives, in a full one-loop scan with these screened masses, the largest smooth $m_s=3.9$--$4.8$, $10$--$15$ and $26$--$32\keV$ for $n=1$, $10$ and $100$ at $\fa=10^9\GeV$.
These are reproduced to within $\sim40\%$ by $m_s\lesssim\sqrt{n/12}\,T_c^2/\fa$, which corresponds to $\sqrt\kappa\,\fa\lesssim T_c$.

\section{Saxion couplings and the stellar recast}\label{app:stars}
\emph{Nucleons.}
The PQ-charged up quark gives the saxion a coupling $g_N=f_{Tu}m_N/\fa$ through the nucleon sigma term.
The Roy--Steiner determination of the sigma term, $\sigma_{\pi N}=59.1\pm3.5$~MeV, gives $f_{Tu}^p=0.0208\pm0.0015$ and $f_{Tu}^n=0.0189\pm0.0014$~\cite{Hoferichter:2015dsa}, i.e.\ $0.0199\pm0.0015$ averaged over the equal numbers of protons and neutrons in helium.
Lattice determinations of $f_{Tu}+f_{Td}$ are lower by a factor $0.6$--$0.8$.
Following Ref.~\cite{Hoferichter:2017olk}, which takes the mean of lattice and phenomenology, $f_{Tu}+f_{Td}=0.052\pm0.012$, we use $f_{Tu}\simeq0.0165\pm0.004$.
With the phenomenological value $0.0199$ all couplings rise by 21\%. All points of Table~\ref{tab:bench} remain allowed ($g_N/g_\star\le0.88$), and the floor of the window rises by $0.3\keV$ for $\fa\gtrsim10^9\GeV$ and by up to $3\keV$ at the SN~1987A edge, where bremsstrahlung sets it.

\emph{Higgs mixing.}
Expanded around the vacuum, the portal $-\lambda_{HP}|P|^2|H_1|^2$ of Appendix~\ref{app:charges} contains a term proportional to the product of the saxion and Higgs fields. The physical saxion therefore has a small Higgs component, given by the mixing angle
\begin{equation*}
\theta_{sh}\simeq\frac{\sqrt2\,\lambda_{HP}\,\fa v}{m_h^2}=\frac{2\sqrt2\,\Lambda^2v}{\fa m_h^2},
\end{equation*}
with $v=174\GeV$ as before; $\theta_{sh}$ is not related to the axion angle $\theta$. Through this component the saxion couples like a Higgs boson, but more weakly by a factor $\theta_{sh}$: the coupling is $\theta_{sh}m_e/(\sqrt2v)$ to electrons and $\theta_{sh}f_Nm_N/(\sqrt2v)$ to nucleons, with $f_N\simeq0.3$.

\emph{Red-giant bremsstrahlung.}
When an electron scatters off a helium nucleus in the degenerate core, either of them can radiate a saxion. This bremsstrahlung is the dominant continuum process. Each particle contributes to the amplitude in proportion to its coupling divided by its mass and to the momentum it receives in the collision. The two momenta are opposite, so the two contributions enter with opposite signs. For slow electrons the amplitude is proportional to $g_e/m_e-g_N/m_N$~\cite{Bottaro:2023gep}. The electrons in the core are relativistic, and the cancellation is then only partial. We write the bound as
\begin{equation}
\begin{aligned}
&X_e^2+X_N^2-2\rho\,X_eX_N<1,\\
&X_e=\frac{1}{g_e^{\rm brem}}\,\frac{\theta_{sh}m_e}{\sqrt2\,v},\quad
X_N=\frac{1}{g_N^{\rm brem}}\Big(g_N+\frac{\theta_{sh}f_Nm_N}{\sqrt2\,v}\Big).
\end{aligned}
\end{equation}
Here $g_e^{\rm brem}(m_s)$ and $g_N^{\rm brem}(m_s)$ are the bounds on a saxion that couples only to electrons or only to nucleons, computed below, and $g_N$ is the direct coupling of the up quark, Eq.~\eqref{eq:gN}. All couplings are positive in our model, because the masses of the up quark and of the particles that couple to $H_1$ both increase with $r$. The coefficient $\rho$ measures how far the two contributions overlap in direction and energy. It would be one for slow electrons, and we find $\rho\simeq0.90$ for the electron velocity in the core, about $0.6$.
For massless scalars Ref.~\cite{Bottaro:2023gep} estimates $g_N<7\times10^{-12}$ and $g_e<4\times10^{-15}$ by rescaling the red-giant axion bound at a single temperature, $T=10^8$~K $\simeq8.6\keV$. Since scalar emission grows as $T^2$ and axion emission as $T^4$, the result depends on where in the core the emission happens.
We therefore compute the emission over a core profile. For the local rate we use the soft-emission limit: screened Mott scattering of degenerate electrons on helium, with the structure function of Ref.~\cite{Bottaro:2023gep}, Pauli blocking, and the emission current $g\,m/(p\cdot k)$ of each particle. For a scalar of mass $m_s$, emission from the nucleus is suppressed by $(1-m_s^2/\omega^2)^{3/2}$; emission from the relativistic electrons is suppressed somewhat more, and we integrate it exactly.
At $\rho=10^6$~g\,cm$^{-3}$ and $T=6\keV$ this reproduces the screening parameter and Fermi velocity of Ref.~\cite{Bottaro:2023gep}.
We integrate over a degenerate helium core with central density $(0.8$--$1.2)\times10^6$~g\,cm$^{-3}$ and an off-centre temperature maximum of $8$--$9\keV$, and we redo the rescaling of the axion bound over the same profile.
Most of the core is cooler than $8.6\keV$, so the massless bounds become stronger by $6$--$21\%$. Near $16\keV$ this is offset by the stronger suppression of massive emission, and both bounds agree with the single-temperature estimate at $8.6\keV$ to about $10\%$. There they vary by only $2\%$ between profiles, because a hotter core weakens the massless bound but suppresses massive emission less.
The remaining uncertainty is that of the axion rescaling itself, which a stellar-evolution calculation would remove.

\emph{Resonant emission and HB stars.}
Below the core plasma frequency the saxion mixes resonantly with the longitudinal plasmon.
For a degenerate, mildly relativistic electron gas with $\rho_c\approx(0.7$--$1)\times10^6$~g\,cm$^{-3}$, $\omega_p\approx15$--$18\keV$.
We digitise the RG resonant and HB continuum limits on $\alpha_{\phi NN}=g^2/4\pi$ from Fig.~5 of Ref.~\cite{Hardy:2016kme} (uncertainty of a factor of two in $\alpha_{\phi NN}$).
The RG resonant limit is $g<1.1\times10^{-12}$ up to $\sim8\keV$ and weakens steeply above; the HB limit is $g<2.5\times10^{-11}$ for light scalars and $5.8\times10^{-11}$ at $16\keV$.
At $\fa\simeq10^9\GeV$ the lower edge of the window, $m_s\simeq15\keV$, is where the forced $g_N$ crosses the weakening resonant curve. This crossing lies below $16\keV$, where our digitised curve ends, so extending the curve to $18\keV$ leaves it unchanged.

\emph{Uncertainty of the floor.}
We adopt the resonant bound of Ref.~\cite{Hardy:2016kme}. Our own calculation reproduces it for a central density of about $0.8\times10^6$~g\,cm$^{-3}$, which we take as our reference. The bound ends at the plasma frequency of the core, so the floor rises with the assumed density, by about $0.7\keV$ for every $10\%$. To estimate how much the floor can move, we vary the density by about $20\%$ around the reference value, the core profile used for bremsstrahlung, $f_{Tu}$ within its error, our reading of the published curves by a factor of two in $\alpha_{\phi NN}$, and the energy-loss criterion by a factor of two. Combining these in quadrature, the floor is $14.8^{+1.7}_{-1.5}\keV$ at B2, $14.7^{+1.4}_{-1.5}\keV$ at B1 and $14.9^{+2.5}_{-1.5}\keV$ at $\fa=10^9\GeV$. At $\fa=0.8\times10^9\GeV$, where bremsstrahlung and the resonant bound give the same floor, it is $15.3^{+6}_{-0.7}\keV$; the large upper error reflects the slow variation of the bremsstrahlung bound with mass. At B2, bremsstrahlung would set the floor only if its bound were more than $30\%$ stronger than our estimate.

\emph{Bound on $\Lambda$.}
The Higgs mixing first reduces the emission, because it cancels part of the $u$-quark contribution, and dominates only at larger $\Lambda$. Bremsstrahlung then gives $\Lambda\lesssim21\GeV$ at B2 and $22\GeV$ at B1, with a variation of about $1\%$ between the core profiles. The same combination of couplings enters resonant emission, for which we estimate a similar limit, $\Lambda\lesssim25\GeV$ at B2. We have not included emission through the electron coupling in HB stars, which could give a comparable limit. The dark-radiation bound of Sec.~\ref{sec:hd} is stronger than all of these.

\section{Dynamics}\label{app:dyn}
\emph{Adiabaticity.}
Small radial perturbations of a circular orbit oscillate at $\omega_r^2=V''+3V'/r$, which is $\simeq4V''(0,T)=4[m_0^2(T)-m_0^2(T_c)]$ deep in the quadratic bowl.
At $\Tst$, $\omega_r\simeq2\thd\approx8\keV$ at B2 and $H\approx2.4\times10^{-5}$~eV, so $\omega_r/H\approx3\times10^8$ and $\omega_r^2/H^2\sim10^{17}$. The ratio is smallest just below $T_c$, where the potential is flattest, and is still about $7\times10^7$ there. The separation is this large because $\omega_r$ is a keV scale, while $H\sim T^2/M_{\rm Pl}$; the orbit tracks the instantaneous solution of Eq.~\eqref{eq:orbit}.

\emph{Uniqueness and stability.}
A circular orbit at fixed $n_\theta$ solves $r^3V'(r)=n_\theta^2$.
If $r^3V'$ increases monotonically, the solution is unique, and $\omega_r^2>0$ follows.
We check this numerically with the full one-loop potential at every temperature for all points of Table~\ref{tab:bench}.
Because there is a single orbit at every $T$, the transition at $T_c$ is a smooth outward drift.
The residual oscillation is $\delta r/\fa\lesssim H/\omega_r\sim10^{-8}$, which gives $Y_s\sim10^{-11}$.

\emph{Q-balls.}
A rotating condensate fragments into Q-balls if $V/r^2$ decreases with $r$.
In the local quartic approximation to the bowl, $V-V(0)=\frac12V''(0,T)r^2+\frac14\lambda r^4$ with $\lambda>0$, so $[V-V(0)]/r^2$ increases with $r$, including as $V''(0,T)$ changes sign. This is the small-radius regime relevant to freeze-out.

\emph{Defects.}
At freeze-out for B2, $r\simeq0.03\fa\approx3.4\times10^7\GeV$ (Fig.~\ref{fig:bowl}), while thermal fluctuations of $P$ are at most $T/\sqrt{12}\approx40\GeV$.
For an initially coherent condensate, such fluctuations are insufficient to drive the field through the origin, and no strings are expected to form at $T_c$.
This differs from a field that oscillates through the origin with no charge, where short-lived strings do form.
With $N_{\rm DW}=1$ there are no stable domain walls.

\section{Initial conditions}\label{app:init}
The main text assumes a rotation that is already present, nearly circular and coherent. The bowl mechanism does not depend on how this rotation began, but a complete model has to provide it. Here we work out the conditions that its origin must satisfy, apply them to the simplest kick, and identify the most promising directions. Numbers are for B2 unless stated otherwise.

\emph{The standard kick.}
In axiogenesis the saxion starts at a large field value, for example because it is light during inflation, and a PQ-breaking operator $P^n/M_*^{n-4}+\mathrm{h.c.}$ with $n>4$, suppressed by a cutoff scale $M_*$, then kicks it in the angular direction~\cite{Co:2019wyp,Co:2019jts}. The effect of the operator grows as $|P|^n$. The kick therefore has to happen at a radius $r_k\gg\fa$. The operator then becomes negligible as the radius shrinks, and it stays negligible when the field moves out again to $\fa$ at the end of the bowl. If the kick happened at $r_k\lesssim\fa$ instead, the PQ violation would turn on again at that point and change the charge after the baryon asymmetry has been produced. We therefore require $r_k\gg\fa$ for any kick of this type.

\emph{Ellipticity, $\varepsilon$.}
Such a kick also sets the radial mode in motion. The radius then oscillates around that of the circular orbit, and this oscillation is a population of saxions. The circular orbit has the lowest energy at fixed charge, so the oscillation does not grow, but it disappears only if its energy goes into other particles. For $\delta r/r=\varepsilon$ the number of radial quanta is $n_r\simeq\varepsilon^2n_\theta$. Without damping they survive as saxions with $Y_s\simeq\varepsilon^2Y_\theta$, which later decay to axions. Keeping their contribution to $\DNeff$ below 0.05 requires $\varepsilon\lesssim3\times10^{-4}$ at $\fa=10^9\GeV$ ($7\times10^{-4}$ for the Planck limit).

The most important damping comes from the $N$ gas. The radial oscillation shifts $M_N=yr/\sqrt2$, and the $N$'s relax at their collision rate $\Gamma_N$, which gives a friction
\begin{equation}
\begin{aligned}
\Gamma_\phi&=N\,\frac{y^2}{2}\,\chi_M\,\frac{\Gamma_N}{\omega_r^2+\Gamma_N^2},\\
\chi_M&=\frac{1}{\pi^2}\int dp\,p^2\,\frac{M_N^2}{E^2}\,\frac{f(1-f)}{T}.
\end{aligned}
\end{equation}
This is the only important channel. The saxion is too light to decay into two $N$'s, and because the oscillation is the same everywhere in space, a freely moving $N$ cannot absorb energy from it; energy is lost only when the $N$'s scatter or decay. Couplings to $u,\mu,\tau$ and the Higgs portal give $\Gamma/H<10^{-9}$.
Before $T_c$, $M_N\ll T$ and $\Gamma_\phi/H<10^{-2}$, so $\varepsilon$ is conserved through $\Tst$; for the same reason a thermal $P$ bath never forms.
Between $T_c$ and $\sim40\GeV$, $M_N\sim T$ and $\Gamma_\phi/H\approx1$--$5$. The radial quanta are then reduced by $e^{-D}$, with $D\approx0.3K$ from the thermal rate and $\approx1.4K$ when $N$ decays are included.
The bound becomes $\varepsilon\lesssim3\times10^{-4}e^{D/2}$. Because $D$ is in the exponent, the bound is sensitive to the damping rate. For the minimal seesaw ($K\simeq3.5$) the bound is $\varepsilon\lesssim5\times10^{-4}$ with the thermal rate alone and $3\times10^{-3}$ with decays; for $K\simeq10$ the two values are $1.5\times10^{-3}$ and $0.3$. An $\mathcal O(1)$ ellipticity is erased only for $D\gtrsim16$, that is, $K\gtrsim12$ with $N$ decays and $K\gtrsim50$ without them.

This friction acts mainly after $T_c$, and is weak at earlier times even if the kick happens at $r\gg\fa$. The $N$'s are then heavier, but what matters is $M_N/T$. For a circular orbit with the required charge, $r$ is proportional to $T$ in the bowl, so $M_N/T\approx0.03$ at all temperatures above about $200\GeV$, and $\Gamma_\phi/H<10^{-3}$. An elongated orbit can reach $M_N\sim T$, where the friction is strongest, but at high temperature the $N$'s scatter less than once per Hubble time. We find $\Gamma_\phi/H\lesssim0.4$ at $240\GeV$ and less than $0.1$ above $1$~TeV, even for $K=12$. For $M_N\gg T$ the $N$'s are too rare to damp anything.

\emph{Fragmentation.}
If the potential is flatter than quadratic, a rotating condensate can lower its energy by collecting its charge in clumps. This does not happen around freeze-out, where the bowl is steeper than quadratic (Appendix~\ref{app:dyn}), but it can happen at higher temperatures. The question is how the angular velocity changes with radius: if larger orbits rotate more slowly, clumps grow. With $W\equiv V'/r=\thd^2$ and $d\equiv dW/d\ln r$, a perturbation of wavenumber $k$ and frequency $\omega$ obeys
\begin{equation}
\omega^4-\omega^2(2k^2+4W+d)+k^2(k^2+d)=0 .
\end{equation}
The sign of $d$ tells whether the potential is steeper ($d>0$) or flatter ($d<0$) than quadratic. The perturbation grows if $d<0$ and $k^2<-d$, at a rate of up to about $|d|/(4\thd)$. The tree-level potential contributes $d=m_s^2r^2/\fa^2>0$. The loops of the $N$'s contribute a term that decreases logarithmically with temperature. If the $N$'s are in equilibrium, the sum changes sign at $T\approx242$, $229$ and $214\GeV$ for B1, B2 and B3, and the potential is slightly flatter than quadratic above this temperature. If the $N$'s have not yet reached their full equilibrium abundance, the sign can change at a much higher temperature, up to about $6$~TeV; we return to this case at the end of this appendix, under ``Other variations''. In the unstable range $|d|/W$ is only $10^{-4}$--$10^{-3}$ up to a few TeV, but $\thd/H\sim10^8$--$10^9$, so clumps grow $10^3$--$10^4$ times faster than the Universe expands. We have computed the response of the $N$'s to the clumps without assuming collisions, since they cross a clump long before they scatter or the clump grows. The analysis is linear and does not describe the final state. When the Universe cools and $d$ becomes positive, clumps are no longer favoured and should dissolve. Their energy does not disappear, however, and we expect it to remain as radial motion of order one, equivalent to $\varepsilon\sim1$.

\emph{Keeping the neutrinos in the plasma.}
The bowl exists only where $M_N\lesssim T$. At larger radius the $N$'s are too heavy to be present in the plasma, their thermal mass switches off, and their vacuum loop makes the potential fall. Let $r_k$ be the radius at which the field is kicked and $T_k$ the temperature at that time. Since $M_N$ is proportional to $r$ and equals $217\GeV$ at $r=\fa$, the condition $M_N\lesssim T_k$ gives $r_k\lesssim\fa\,(T_k/217\GeV)$.

\emph{Constraints on a single-operator kick.}
In the simplest case a single operator has to meet two conditions. At the kick it must be strong enough to produce the charge. The charge density obeys $\dot n_\theta+3Hn_\theta=-\partial_\theta V$, so producing $n_\theta$ within a Hubble time requires $|\partial_\theta V|\gtrsim Hn_\theta$. Today the same operator must be weak enough not to spoil the solution of the strong CP problem. It pushes the axion away from the CP-conserving minimum of the QCD potential, whose curvature is the topological susceptibility $\chi$, with $\chi^{1/4}=75.6$~MeV~\cite{Borsanyi:2016ksw}. The displacement must be below $10^{-10}$, so $|\partial_\theta V|\lesssim10^{-10}\chi$ at $r=\fa$. Since $\partial_\theta V\propto r^n$, the two conditions together give
\begin{equation}
\Big(\frac{r_k}{\fa}\Big)^n\gtrsim\frac{Hn_\theta|_{T_k}}{10^{-10}\chi}.
\label{eq:quality}
\end{equation}
The cutoff $M_*$ has dropped out, because the same operator appears on both sides. For a kick at $T_k=240\GeV$ the right-hand side is about $10^{12}$.

The radius $r_k$ is not free either. On a circular orbit Eq.~\eqref{eq:orbit} gives $r^2=Y_\theta s/\thd$, and since $s\propto T^3$ and $\thd\propto T$ in the bowl, the required charge corresponds to $r_k\simeq1.2\times10^{-4}\,\fa\,(T_k/{\rm GeV})$ for $N$'s in equilibrium. At $240\GeV$ this is $0.03\,\fa$, and it stays below $\fa$ for all $T_k\lesssim8$~TeV. A kick below this temperature on a circular orbit does not meet the requirement $r_k\gg\fa$.

One can give up the circular orbit and kick the field at the largest radius where the $N$'s are still in the plasma. At $240\GeV$ this is $(240/217)\,\fa\approx1.1\,\fa$, so $r_k/\fa$ is barely above one, and Eq.~\eqref{eq:quality} would need $n$ of a few hundred.

The requirement $r_k\gg\fa$ thus points to early kicks, at $T_k\gg8$~TeV on a circular orbit. These do satisfy Eq.~\eqref{eq:quality}, with $n\ge15$ for a circular kick at $10^6\GeV$ and $n\ge8$ at $T\sim10^{11}\GeV$. The rotation then passes through the temperatures at which it can fragment. A single-operator kick therefore has to be early to preserve the axion quality, and has to be combined with a way to remove the radial motion that fragmentation leaves behind. Alternatively, the charge can have a different source. We consider these two directions in turn.

\emph{Directions for a complete model.}
\begin{itemize}
\item \emph{Strong damping.} The $N$'s that make the bowl can also remove the radial motion after $T_c$, so the model already contains the ingredient that is needed. The estimate above requires $K\gtrsim12$--$50$, instead of the minimal $K\approx2$--$5$. Without cancellations in the seesaw, $\sum m_\nu$ grows in proportion to $K$. At the lower end, $K\simeq12$, it is about $0.10$~eV for the parameters of B2 and $0.13$~eV for B3: still of the observed order, but in tension with cosmological bounds~\cite{DESI:2025zgx}. Larger $K$ is natural if lepton number is approximately conserved (Appendix~\ref{app:charges}), although the bowl then no longer predicts the scale of the light-neutrino masses. The estimate is for a homogeneous oscillation; a lattice simulation would show whether it holds for a fragmented condensate, and whether $\thd(\Tst)$ and the charge are preserved. We consider this the most promising option.
\item \emph{A different source of the charge.} The two conditions on the operator compete only because the same operator acts at the kick and today. They decouple if the PQ breaking depends on another field and disappears later, or if another rotating field transfers its charge to $P$ below the fragmentation temperature. The energy required is small, about $5\times10^{-6}$ of the radiation. Such a mechanism must also produce a nearly circular orbit. We leave an explicit construction to future work.
\end{itemize}

\emph{Other variations.} We have also checked three changes within the model, which by themselves do not remove the constraints on a single-operator kick. First, the $N$'s may be below their equilibrium abundance when the rotation starts. With the smallest abundance that still gives the observed $Y_B$ (Appendix~\ref{app:cap}), the instability moves up to $T\approx6$~TeV if slow and fast $N$'s are equally underabundant, where the orbit is at $r\approx\fa$. If the slow $N$'s fill first, the instability instead starts at about the same temperature as in equilibrium, $T\approx229\GeV$ for B2. Second, scalars coupled to $P$ with a screened thermal mass, as in Appendix~\ref{app:cap}, make $d$ more negative and so do not offset the loops of the $N$'s. Third, the larger of the two solutions for $y^2$ below the cap (Sec.~\ref{sec:cap}) lowers the fragmentation temperature, but only to about $200\GeV$.

The initial condition is thus a separate question from the mechanism. The cap on the saxion mass, the exclusion of bowls with one or two species, and the relation between $\thd(\Tst)$ and the baryon asymmetry do not depend on how the rotation began. For the right-handed-neutrino model, an explicit origin of the rotation is still needed, and the conditions derived here specify what it has to provide.

\section{Saxion freeze-in and dark radiation}\label{app:relic}
\emph{Channels.}
We compute the saxion yield from the following channels:
\begin{itemize}
\item Direct Yukawa couplings. The masses of $\tau$, $\mu$ and $u$ are proportional to $r$, so the saxion couples to them with strength $g_f=m_f/\fa$. It can then be emitted from the fermion line in Compton scattering, $f\gamma\to fs$ (for quarks also $fg\to fs$), and in annihilation, $f\bar f\to\gamma s$ or $gs$. We use the exact cross sections and gauge-invariant thermal masses.
\item Higgs mixing. Any process that emits a Higgs boson can emit a saxion instead, with an amplitude reduced by the mixing angle $\theta_{sh}(T)$ (Appendix~\ref{app:stars}). For light fermions these are the processes above with $g_f=\theta_{sh}(T)\,m_f/(\sqrt2v)$. For top quarks and gauge bosons we use the rates of Ref.~\cite{Fradette:2018hhl}, rescaled to our $\theta_{sh}(T)$.
\item Production at high temperature. Above the electroweak scale the Yukawa coupling becomes a contact interaction between the saxion, a Higgs boson and two fermions, a dimension-5 operator suppressed by $1/\fa$, and scatterings such as $f\bar f\to H_1s$ produce saxions. We use this description up to $T=m_2/3$. At higher temperatures $H_2$ itself is present in the plasma, and it produces saxions through the decay $H_2\to H_1s$.
\end{itemize}
Table~\ref{tab:relic} lists the contributions at B2.
The $\tau$ and $\mu$ channels dominate; they peak at $T\sim m_f/3$. The dominant direct contribution is independent of $m_2$ and $\Lambda$. The Higgs-mixing contribution grows as $\Lambda^4$; the subleading heavy-doublet contribution also depends on the heavy-sector parameters.
Channels active only in the bowl phase ($s\leftrightarrow NN$ scattering, axion--saxion conversion, $s\,aG\tilde G$) have $\Gamma/H\lesssim2\times10^{-7}$.
The total, $Y_s=5.0\times10^{-6}$, is $2\times10^{-3}$ of the equilibrium yield, so the saxion never thermalises.

\begin{table}[h]
\caption{Saxion freeze-in yield at B2 ($\fa=1.08\times10^9\GeV$, $T_c=127.3\GeV$, $m_2=0.5\TeV$), at $\Lambda=3\GeV$ and at the P-ACT-LB cap, $\Lambda=8.3\GeV$.}
\label{tab:relic}
\begin{ruledtabular}
\begin{tabular}{lcc}
channel & $\Lambda=3\GeV$ & $\Lambda=8.3\GeV$ \\
\hline
direct $\tau$ & $3.8\times10^{-6}$ & $3.8\times10^{-6}$ \\
direct $\mu$ & $1.1\times10^{-6}$ & $1.1\times10^{-6}$ \\
direct $u$ & $9.2\times10^{-9}$ & $9.2\times10^{-9}$ \\
Higgs mixing (light $f$) & $8.3\times10^{-10}$ & $4.9\times10^{-8}$ \\
Higgs mixing ($t$, $W$, $Z$) & $2.8\times10^{-8}$ & $1.7\times10^{-6}$ \\
dim.~5 & $1.9\times10^{-8}$ & $1.9\times10^{-8}$ \\
$H_2$ decays & $3.3\times10^{-8}$ & $2.5\times10^{-7}$ \\
\hline
total $Y_s$ & $5.0\times10^{-6}$ & $6.9\times10^{-6}$ \\
$\DNeff$ (incl.\ 0.03 from axions) & 0.13 & 0.17 \\
\end{tabular}
\end{ruledtabular}
\end{table}

\emph{Decay and $\DNeff$.}
The saxion decays to two axions with $\tau_s=32\pi\fa^2/m_s^3=2.0\times10^{10}$~s at B2, when $T_{\rm dec}\approx9$~eV, before matter--radiation equality.
The saxions are non-relativistic long before they decay (their momenta are $\sim15$~eV at $T_{\rm dec}$).
We integrate
\begin{equation}
\dot\rho_s=-3H\rho_s-\rho_s/\tau_s,\qquad \dot\rho_a=-4H\rho_a+\rho_s/\tau_s,
\end{equation}
with radiation, matter (equality at $T_{\rm eq}=0.8$~eV), $\rho_s$ and $\rho_a$ in $H$, from $T=1\keV$ until the decay is complete.
Then $\DNeff=7.45\,\rho_a/\rho_R$, where $\rho_R$ includes photons and three neutrinos.
At B2 this gives $\DNeff^{(s)}=0.102$.
A sudden decay at $t=\tau_s$ overestimates this by 10\%, close to the radiation-era factor $1/\Gamma(3/2)=1.13$.
To this, thermal axions from the decoupled bath add $0.03$.
The remaining uncertainty comes from the freeze-in rates, mainly the thermal masses in the $\tau$ channels, and is about 10\%.

\section{Phenomenology of $H_2$}\label{app:hd}
\emph{Couplings and decays.}
In this appendix $H$, $A$ and $H^\pm$ always denote the neutral scalar, neutral pseudoscalar and charged components of the heavy doublet $H_2$, not the observed Higgs boson $h$. They are degenerate at $m_2$ up to $\mathcal O(v^2/m_2)$ splittings.
The couplings of $H$ and $A$ to $u$, $\mu$ and $\tau$ are $m_f\tan\beta/(\sqrt2v)$ with $\tan\beta=m_2/\Lambda$, smaller than the Yukawa couplings of Appendix~\ref{app:charges} by $\sqrt2$ because $H$ and $A$ share the neutral component of $H_2$.
Since $y_\tau\gg y_\mu\gg y_u$, $\mathrm{BR}(H/A\to\tau\tau)=\mathrm{BR}(H^\pm\to\tau\nu)=0.996$ and $\mathrm{BR}(H/A\to\mu\mu)\simeq m_\mu^2/m_\tau^2\approx0.4\%$.

\emph{Resonant production.}
At the LHC the heavy scalars are produced singly from the up quarks in the proton. The cross sections for $u\bar u\to H,A$ and $u\bar d\to H^+$ scale as $y_u^2\propto(m_2/\Lambda)^2$.
We compare $\sigma(u\bar u\to H+A)\times\mathrm{BR}$ with the ATLAS gluon-fusion $\tau\tau$ limits~\cite{ATLAS:2020zms}, and $\sigma(H^\pm)\simeq0.75\,\sigma(H+A)$ with the $W'\to\tau\nu$ limits~\cite{ATLAS:2024tzc}.
For $y_\tau<\sqrt{4\pi}$ the predicted signal remains below both limits.
The dimuon search~\cite{ATLAS:2019erb}, which excludes parts of the $\mu$-only variant at low $\fa$, loses its power once $\tau$ is on $H_2$.

\emph{Pair production.}
$H_2$ has the gauge quantum numbers of a left-handed slepton doublet, so Drell--Yan production of $H^+H^-$, $H^\pm H$, $H^\pm A$ and $HA$ has the stau-doublet cross sections.
With $\mathrm{BR}(H^\pm\to\tau\nu)\simeq1$, $H^+H^-\to\tau\nu\tau\nu$ has the topology of $\tilde\tau^+\tilde\tau^-\to\tau\tilde\chi^0\tau\tilde\chi^0$ with a massless neutralino.
The ATLAS $\tilde\tau_L$ limit~\cite{ATLAS:2024fub} then gives $m_2>0.43\TeV$ from $H^+H^-$ alone; the neutral channels, with four $\tau$'s, would strengthen it.
For the $\mu$-only variant the analogous smuon searches suggest $m_2\gtrsim0.6\TeV$; we have not recast them.

\emph{Charged-Higgs exchange in meson decays.}
Tree-level $H^\pm$ exchange interferes with the $W$ in $P\to\mu\nu$, but not in $P\to e\nu$, because $e$ is on $H_1$.
With $\tan^2\beta/m_2^2=1/\Lambda^2$,
\begin{equation}
\Gamma(P\to\mu\nu)=\Gamma_{\rm SM}(1-x_P)^2,\qquad x_P=\frac{m_P^2\,m_u}{(m_u+m_{q'})\Lambda^2},
\end{equation}
where $m_{q'}$ is the mass of the down-type quark in the meson $P$ ($m_d$ for the pion). The result does not depend on $m_2$ or $\fa$.
For the pion $\delta R_\pi=2x_\pi$, as quoted in Sec.~\ref{sec:hd}; kaon and $B$ ratios give weaker constraints.
Loop corrections to $(g-2)_\mu$ are $|\Delta a_\mu|\lesssim10^{-10}$ and partly cancel between $H$ and $A$.

\bibliography{refs}

\end{document}